\documentclass[12pt]{article}
\usepackage{amssymb}
\usepackage{amsfonts}
\usepackage{amsmath}
\usepackage{cite}
\usepackage[]{hyperref}
\input xy
\xyoption{all}

\numberwithin{equation}{section}

\begin{document}

\vspace*{0.5in}

\begin{center}

{\large\bf Examples of AdS duals to decomposition}

Eric Sharpe \\
Department of Physics MC 0435 \\
850 West Campus Drive\\
Virginia Tech \\
Blacksburg, VA  24061

{\tt ersharpe@vt.edu}

\end{center}

In this paper we identify examples of AdS duals to boundary CFTs exhibiting decomposition, in which a QFT in $d$ dimensions with a global $(d-1)$-form symmetry is equivalent to a disjoint union of theories.  We primarily focus on examples in AdS$_3$/CFT$_2$, for Dirichlet boundary conditions for which the partition function of the boundary theory has been described by e.g.~Eberhardt as a grand canonical ensemble. For those boundary conditions, the 2-dimensional boundary theories have a global 1-form symmetry, and hence necessarily decompose.  Decomposition is distinct from ensembles in the sense of JT gravity, and we use results on boundary partition function factorization to clarify that the boundary theories exhibit decomposition, not ensembles.  This implies that the boundary theory sits in a single $\alpha$-state, consistent with a swampland claim of McNamara-Vafa.  We also discuss AdS duals of topological point operators and boundary domain walls, as well as related structures in the decomposition of two-dimensional pure Yang-Mills, interpreted as a string theory.  
More generally, AdS$_{d+1}$ theories with Dirichlet boundary conditions on gauged $d$-form tensor potentials exhibit decomposition in the boundary CFT.
Changing the AdS boundary conditions can be interpreted as gauging either a $(d-1)$-form or
$(-1)$-form symmetry on the boundary, respectively undoing or recreating the decomposition.

\begin{flushleft}
December 2026
\end{flushleft}

\newpage
\tableofcontents 
\newpage

\section{Introduction}

The purpose of this paper is to identify and understand examples of AdS duals
to CFTs exhibiting decomposition.  Decomposition (see e.g.~\cite{Hellerman:2006zs,Pantev:2005rh,Pantev:2005wj,Pantev:2005zs,Sharpe:2014tca,Sharpe:2019ddn,Tanizaki:2019rbk,Komargodski:2020mxz,Cherman:2020cvw, Nguyen:2021naa,Pantev:2023dim,Sharpe:2023lfk,Najjar:2025htp,Lin:2025oml,Robbins:2025urk, Perez-Lona:2025add,Khlaif:2025jnx,Gu:2020ivl,Eager:2020rra,Robbins:2020msp,Robbins:2021lry,Robbins:2021ibx, Robbins:2021xce,Sharpe:2021srf,Sharpe:nankai,Sharpe:2022ene,Pantev:2022kpl,Pantev:2022pbf,Lin:2022xod, Robbins:2022wlr,Perez-Lona:2023llv,Perez-Lona:2023djo,Pantev:2024kva,Perez-Lona:2024sds,Caldararu:2025eoj, 
Perez-Lona:2025ncg,Perez-Lona:2025eoa, Perez-Lona:2025wup,Yu:2024jtk, Sharpe:2019yag, Caldararu:2010ljp, Hellerman:2010fv, Anderson:2013sia, Sharpe:2010zz, Sharpe:2015mja, Gu:2018fpm,Santilli:2024dyz,Addington:2012zv,Sharpe:2012ji,ajt1,ajt2,ajt3,t1,gt1,xt1,Meynet:2022bsg,Damia:2024kyt,Sharpe:2024ujm})   is
often briefly stated as the observation that a quantum field theory 
in $d$ dimensions
with a global
$(d-1)$-form symmetry
is equivalent to a disjoint union of other theories, without
$(d-1)$-form symmetries.  It has been observed and characterized in
two-dimensional orbifolds (see e.g.~\cite{Hellerman:2006zs,Robbins:2020msp,Robbins:2021lry,Robbins:2021ibx,Robbins:2021xce})  and gauge theories (see e.g.~\cite{Sharpe:2014tca,Komargodski:2020mxz,Cherman:2020cvw,Nguyen:2021naa,Gu:2020ivl,Eager:2020rra,Santilli:2024dyz}),
three-dimensional orbifolds and Chern-Simons theories (see e.g.~\cite{Pantev:2022kpl,Pantev:2022pbf,Perez-Lona:2023llv,Pantev:2024kva}),
and four-dimensional gauge theories (see e.g.~\cite{Tanizaki:2019rbk}).
It has been studied in two-dimensional mirror constructions \cite{Pantev:2005zs,Gu:2018fpm},
two-dimensional orbifolds by noninvertible symmetries
\cite{Perez-Lona:2023djo,Perez-Lona:2024sds,Perez-Lona:2025ncg,Perez-Lona:2025wup},
and realized in SymTFT constructions \cite{Yu:2024jtk,Lin:2025oml,Robbins:2025urk}.
Decomposition has also been applied in many places,
including
anomaly resolution \cite{Robbins:2021xce,Robbins:2021lry,Perez-Lona:2025ncg}, IR limits of two-dimensional pure supersymmetric
gauge theories \cite{Gu:2020ivl,Eager:2020rra}, 
nonperturbative realizations of geometry in gauged linear sigma models
\cite{Caldararu:2010ljp,Parsian:2018fhm,Chen:2018qww,Katz:2022lyl,Addington:2012zv,Sharpe:2012ji,Hori:2011pd,Chen:2020iyo,Guo:2021aqj,Halverson:2013eua,Hori:2013gga,Hori:2016txh,Wong:2017cqs,Kapustka:2017jyt,Sharpe:2013bwa,Katz:2023zan,Lee:2023piu,Knapp:2024wwh,Katz:2024wmk,Knapp:2025hnf,Schimannek:2025cok},
Gromov-Witten theory \cite{ajt1,ajt2,ajt3,t1,gt1,xt1}, and 
quantum K theory \cite{Gu:2021yek,Gu:2021beo,Sharpe:2024ujm,Huq-Kuruvilla:2025nlf}.
See for example \cite{Sharpe:nankai,Sharpe:2022ene} for recent overviews of decomposition.

One area in which decomposition has not been extensively studied is the AdS/CFT correspondence
\cite{Maldacena:1997re}.
In particular, although higher-form symmetries have been studied in the context of AdS/CFT, 
and decomposition has been realized in top-down SymTFT constructions for theories with holographic duals
\cite{Yu:2024jtk,Najjar:2025htp}, we do not know of any examples in the literature in which the gravitational dual of a decomposing boundary theory is described.

Therefore,
to study AdS duals of decomposition, one first needs to either identify
or construct some examples in which the boundary theory decomposes.
Unfortunately,
not every CFT admits a (semiclassical) AdS dual,
see for example 
\cite{Benjamin:2015hsa,Heemskerk:2009pn,Hartman:2014oaa,Benjamin:2015vkc, 
Maldacena:2015waa,Perlmutter:2016pkf,Afkhami-Jeddi:2016ntf}.  As a result, a priori one could worry that examples might not even exist.

Our goal in this paper is to identify some existing examples of the AdS/CFT correspondence in which the
boundary CFT decomposes, and study their properties.
Specifically, we interpret some existing examples in which the boundary partition function is a grand canonical ensemble 
(see e.g.~\cite{Eberhardt:2020bgq,Eberhardt:2021jvj,Aharony:2024fid,Benizri:2025bok}) as examples of the desired form, and we study those examples from the perspective of higher-form symmetries and boundary
decomposition.  
Our claims were partially anticipated in \cite{Eberhardt:2021jvj,Benizri:2025bok}, which, at least for AdS$_3$/CFT$_2$ examples, interpreted 
the boundary CFT in these examples as a disjoint union of theories, which is exactly the right setting
for decomposition.

We begin in section~\ref{sect:rev} with a review of decomposition, then in section~\ref{sect:genl} we give an overview of the ideas that will animate the bulk of the paper.  In general terms, one expects decomposition in a $d$-dimensional QFT whenever one has a global $(d-1)$-form symmetry. In AdS$_{d+1}$/CFT$_d$, one can arrange to get such a symmetry in the boundary theory whenever the bulk has a gauged $d$-form tensor potential, with Dirichlet boundary conditions.  

In section~\ref{sect:tensionless}, we study the predictions of decomposition for the case of AdS$_3$/CFT$_2$ and tensionless strings, and compare those predictions to existing results in the (large) literature on AdS$_3$/CFT$_2$.  We clearly distinguish decomposition from ensembles in the sense of JT gravity -- decomposition is a different notion, as we clarify.  We also discuss $\alpha$-states in this language, and study the bulk duals of topological point operators present in the boundary theory because of the higher-form global symmetry.
We outline parallels with decomposition in the Gross-Taylor string picture of pure two-dimensional Yang-Mills theory.
After discussing tensionless strings, in section~\ref{sect:otherdims} we discuss predictions of decomposition for other examples of AdS/CFT and briefly review pertinent literature.  

In section~\ref{sect:alt}, we discuss an alternative construction which yields decomposition on an AdS boundary, involving a finite disjoint union via non-simple boundary conditions, instead of an infinite disjoint union from a bulk gauged tensor field potential.  We conclude in section~\ref{sect:concl} with a few questions for future work.  In appendix~\ref{app:index} we review subtleties in the indexing of the universes of the decomposition, as pertinent for the AdS/CFT examples occupying most of this paper.

\section{Short review of decomposition}  \label{sect:rev}

Briefly, a QFT in $d$ spacetime dimensions with\footnote{
In fact, decomposition can arise in more general circumstances, so the description in terms of $(d-1)$-form symmetries is incomplete, but it will suffice for the purposes of this paper.
} a global $(d-1)$-form $G$ symmetry is equivalent to \cite{Hellerman:2006zs,Sharpe:2014tca,Tanizaki:2019rbk} 
a disjoint union of theories, typically\footnote{
See appendix~\ref{app:index}.
}
indexed by irreducible representations of $G$, for $G$ abelian.  The constituent theories are known as universes.
We list several examples below:
\begin{itemize}
    \item Consider a two-dimensional $SU(2)$ gauge theory with matter that is invariant under the central ${\mathbb Z}_2 \subset SU(2)$.  This theory has a ${\mathbb Z}_2$ one-form symmetry, and is equivalent to a pair of $SU(2)/{\mathbb Z}_2 = SO(3)$ gauge theories, with the same matter but different discrete theta angles.  Formally, we can outline this as
    \begin{equation}
        SU(2) \: = \: SO(3)_+ \sqcup SO(3)_-.
    \end{equation}
    See e.g.~\cite{Sharpe:2014tca} for further details.
    In this case, the $SO(3)_{\pm}$ gauge theories are the universes of the decomposition.
    \item Consider a two-dimensional $\Gamma$ orbifold with a trivially-acting $G \subset \Gamma$.  Suppose for simplicity that $G$ is a subgroup of the center of $\Gamma$.  Then, the orbifold $[X/\Gamma]$ has a $G$ one-form symmetry, and is equivalent to a disjoint union of orbifolds $[X/(\Gamma/G)]$, each with some choice of discrete torsion.  Formally, we can outline this as 
    \begin{equation}
        [X/\Gamma] \: = \: \bigsqcup_{\rho \in {\rm Rep}(G)} [X/ (\Gamma/G)]_{\omega(\rho)},
    \end{equation}
    where $\omega(\rho)$ indicates the choice of discrete torsion, and we use Rep$(G)$ to denote the set of isomorphism classes of irreducible representations of $G$.
    See e.g.~\cite{Hellerman:2006zs} for further details.
    In this case, the $[X/(\Gamma/G)]_{\omega(\rho)}$ orbifolds are the universes of the decomposition.
    \item Consider two-dimensional pure Maxwell theory.  Since there is no matter, this theory has a $U(1)$ one-form symmetry, and so decomposes into universes indexed by 
    Rep$(U(1)) \cong {\mathbb Z}$ \cite{Komargodski:2020mxz,Cherman:2020cvw,Nguyen:2021naa}. In other words, two-dimensional pure Maxwell theory is equivalent to a countably infinite disjoint union of universes, and it can be shown that each universe has a one-dimensional Hilbert space.
    (The resulting theories are known as invertible field theories.) 

    This can be viewed as a special case of an old statement about charge superselection sectors in abelian gauge theories, see e.g.~\cite{Strocchi:1974xh}.  Superselection sectors arising from spontaneous breaking of a discrete symmetry are separated by finite-tension domain walls and mix in finite volume.  Here, in two-dimensional pure Maxwell, the walls are nondynamical, the sectors do not mix even in finite volume, and each is a separate theory, a universe,
    as has been described in \cite{Komargodski:2020mxz,Cherman:2020cvw,Nguyen:2021naa}. 
\end{itemize}
Decomposition is not restricted to two dimensions, but also has been observed in higher dimensions, see for example \cite{Pantev:2022kpl,Pantev:2022pbf,Pantev:2024kva,Perez-Lona:2023llv,Tanizaki:2019rbk}.

We list below a few common features of decomposition, which will appear in this paper:
\begin{itemize}
    \item {\bf Multiple dimension-zero operators.}  Because the theory is a disjoint union, each universe has its own identity operator, hence the theory has multiple dimension-zero operators.  Relatedly, the symmetry operators are topological point operators (TPOs), and linear combinations form projectors onto the states of each separate universe, each appearing within the corresponding universe as the identity.

    The multiplicity of dimension-zero operators in the QFT implies a violation of cluster decomposition
    \cite{Hellerman:2006zs}; however, any disjoint union similarly violates cluster decomposition.  So long as the constituent universes each separately obey cluster decomposition, the violation of cluster decomposition is benign.
    \item {\bf Partition functions.}  On a connected spacetime, the partition function of the decomposing theory is a sum of the partition functions of the universes.

    Furthermore, the separate universes often have different `universal' counterterms, such as Euler-number counterterms which in two-dimensional string theories can be interpreted as dilaton shifts, see 
    e.g.~\cite{Hellerman:2006zs,Sharpe:2023lfk}.  These can be interpreted formally as tensor products with invertible field theories, and in partition functions have the effect of multiplying the contribution of the partition function of any one universe by a factor.  Schematically, on a connected spacetime, the partition function of the decomposing theory can be written
    \begin{equation}  \label{eq:partfn0}
        {\mathfrak Z} \: = \: \sum_{i} \rho_{i} Z_{i},
    \end{equation}
    where the $i$'s index universes, $Z_{i}$ is the partition function of universe $i$, and $\rho_{i}$ is a factor resulting from the counterterms above.
    \item {\bf Undoing decomposition.} 
    Gauging the $(d-1)$-form symmetry selects one universe, with the choice of universe determined by a theta-angle-like phase given in a topological term \cite{Sharpe:2019ddn}.

    The single universe that results from the gauging comes with a quantum dual symmetry, a $(-1)$-form symmetry.  Gauging that quantum dual symmetry returns the original decomposing theory.
    \item {\bf Domain walls.}  The objects charged under the $(d-1)$-form symmetry are real-codimension-one walls between the universes.

    One way to distinguish universes of decomposition from superselection sectors of spontaneous symmetry breaking is via the domain walls \cite{Tanizaki:2019rbk}; in the former case, they are nondynamical, whereas in the latter, they are dynamical.
    \end{itemize}

Finally, we should mention one other property that we will use.
This is a general property of QFTs on disconnected spacetimes, expressing locality\footnote{See e.g.~\cite[chapter 2]{atiyahknot} for a related appearance in topological field theories.
},
and is not specific to decomposition, but it will be helpful later in distinguishing decomposition from ensembles in the sense of JT gravity.
    \begin{itemize}
    \item {\bf Factorization.}  On a spacetime which is a disjoint union, the partition function of a local QFT factorizes.  For example, if the underlying spacetime is the disjoint union $\Sigma_1 \sqcup \Sigma_2$, then the partition function of the local QFT is the product
    \begin{equation}
        {\mathfrak Z}(\Sigma_1 \sqcup \Sigma_2) \: = \: 
        {\mathfrak Z}(\Sigma_1) \, {\mathfrak Z}(\Sigma_2),
    \end{equation}
    where in a decomposition each factor ${\mathfrak Z}(\Sigma_i)$ is of the form~(\ref{eq:partfn0}).
\end{itemize}
Much more can be said about decomposition, but those are the highlights we will need for this paper.

\section{General picture}  \label{sect:genl}

The bulk of this paper will be devoted to AdS$_3$/CFT$_2$ specifically,
but part of the story will seemingly apply in other dimensions as well.
In this section we will outline what we believe is a more general picture,
potentially valid for Freund-Rubin compactifications  \cite{Freund:1980xh} in a variety of dimensions.
In the next section we will specialize to AdS$_3$/CFT$_2$.

\subsection{Boundary conditions}

First, we review well-known results on how
a $p$-form symmetry of a $d$-dimensional boundary CFT is dual to a 
$(p+1)$-form gauge field on AdS$_{d+1}$.
There are two canonical boundary conditions\footnote{
Following \cite[section 5]{Witten:2003ya}, and described in terms of ordinary gauge fields without sources, Dirichlet boundary conditions force $F|_{\partial} = 0$
on the boundary, and Neumann boundary conditions force $*F|_{\partial} = 0$ on the boundary.
In particular, $*F|_{\partial} = 0$ implies $F_{i\perp} = 0$ for $\perp$ a coordinate
normal to the boundary, so in a gauge where $A_{\perp} = 0$, $*F|_{\partial} = 0$ implies
$\partial_{\perp} A_{\parallel} = 0$, hence Neumann.
} on tensor field potentials, Dirichlet and Neumann, and those boundary conditions determine the resulting boundary
physics. Following e.g.~\cite[section 5]{Witten:2003ya}, \cite{Witten:1998wy,Hofman:2017vwr,Marolf:2006nd}, \cite[section 8]{Harlow:2018tng}, \cite[section 2.4]{DeWolfe:2020uzb}, \cite[section 3]{Bergman:2024aly}:

\begin{itemize}
\item Dirichlet boundary conditions:  global $p$-form symmetry.

In this case, the boundary conditions fix a nondynamical $(p+1)$-form tensor potential on the boundary.  The bulk $p$-form gauge symmetry becomes
a global $p$-form symmetry on the boundary, with the boundary global symmetry
arising from the large gauge transformations that do not vanish at infinity,
and with charged $p$-dimensional boundary operators arising from bulk $p$-branes
ending on the boundary.

If the theory arises from a type II string on AdS$_{d+1} \times M_{9-d}$, and the $(p+1)$-form gauge field from a ten-dimensional RR $(p+q+1)$-form gauge field reduced on a cycle $\Sigma_q \subset M_{9-d}$, then the operators charged under the symmetry are dual to D-$(p+q)$-branes wrapping $\Sigma_q$ and extending radially in AdS$_{d+1}$.  In addition, \cite[section 3]{Bergman:2024aly} proposes that symmetry operators can also arise from non-BPS branes.

These are also referred to as regular boundary conditions in e.g.~\cite[equ'n (2.4)]{Wang:2022xoc}.

\item Neumann boundary conditions:  gauged $p$-form symmetry.

In this case, the normal derivative of the bulk $(p+1)$-form is fixed, but the path integral still integrates over the boundary value of the $(p+1)$-form field, meaning that the bulk $p$-form gauge symmetry is also still gauged along the boundary.  The boundary theory has a quantum (dual) symmetry.
Bulk $p$-branes ending on the boundary are no longer gauge invariant, but they can run parallel to the boundary, as a boundary Wilson surface.

These are also referred to as alternate boundary conditions in e.g.~\cite[equ'n (2.4)]{Wang:2022xoc}.
\end{itemize}
See e.g.~ \cite[section 1.1]{Kaidi:2022cpf}, \cite[section II]{Antinucci:2024zjp}, \cite[section 2]{Apruzzi:2024htg}, \cite[section 2.2]{Gagliano:2024off}, \cite{Bergman:2025isp}, \cite[section 3.1]{Bonetti:2025dvm}, \cite[section II]{Mignosa:2025cpg}, \cite[section 2.2]{Lin:2025oml} for closely analogous discussions in SymTFT constructions.

In the case that $p = d-1$,
\begin{itemize}
\item The bulk field is a $d$-form gauge potential $C_d$, with
field strength $F_{d+1} = d C_d$ locally, a top-form on the AdS space.
\item Since $F$ is a top-form, there are no local degrees of freedom.
The equations of motion $d * F = 0$ imply that $*F$ is locally constant.
When charged branes are present, $* F$ is quantized, as $*F =  n$ for
$n \in {\mathbb Z}$.  (We will see that the $n$'s label
universes.)
\item Dirichlet boundary conditions:  
The boundary conditions fix the boundary value
of $C_d$ to be $B_d$, a $d$-form on the boundary, which is the background
field of the boundary global $(d-1)$-form symmetry.

The boundary has a global $U(1)$ $(d-1)$-form symmetry,
and so decomposes.
The bulk path integral sums over flux sectors $n$, weighted by
\begin{equation}
\exp\left(2 \pi i n \int B_d \right).
\end{equation}

The symmetry generators $U_{\sigma}$ of the boundary are the
bulk operators measuring $*F$ near the boundary.  The charged codimension-one
walls of the boundary are the $(d-1)$-branes which are charged under $C_d$,
and which end on the boundary.

\item Neumann boundary conditions in the presence of a topological term we will discuss later fix $*F= n$ on the boundary (in units of brane charge), meaning 
$n$ is fixed on the boundary.   The boundary has a gauged $U(1)$ $(d-1)$-form symmetry.
This `undoes' decomposition \cite{Sharpe:2019ddn}, so that the boundary theory is a single universe of the decomposition.
\end{itemize}

In particular, in this case, for Dirichlet boundary conditions,
the boundary CFT is expected to necessarily decompose.
This is a general observation: whenever the AdS bulk has a 
gauged $d$-form tensor potential, and the $d$-dimensional boundary has Dirichlet
boundary conditions, one expects the boundary theory to decompose.

In the AdS bulk, note that in flux sector $n$, the top-form contributes
a constant to the stress tensor, shifting the effective cosmological
constant.  This is closely akin to the 
mechanism
discussed in e.g.~\cite{Brown:1987dd,Brown:1988kg,Bousso:2000xa},
in which membrane nucleation dynamically cancels out the cosmological
constant.

In a string compactification on AdS$_{d+1} \times X$, bulk $d$-form
gauge fields $C_d$ arise from reducing an $m$-form gauge field $C_m$
on an $(m-d)$-cycle of $X$, resulting in a $U(1)$ gauge field with  ${\mathbb Z}$-valued
flux when the cycle is nontorsion, and a finite analogue otherwise.
In the case the cycle in $X$ is ${\mathbb Z}_{n}$ torsion,
the resulting gauge fields on AdS$_{d+1}$ are realized by a $BF$
theory with periodic scalar $B_0$ and a $d$-form potential $C_d$,
which is closely analogous to the SymTFT for a ${\mathbb Z}_{\ell}$
$(d-1)$-form symmetry 
\cite{Yu:2024jtk,Najjar:2024vmm,Najjar:2025htp,Khlaif:2025jnx, 
Lin:2025oml,Robbins:2025urk,Aloni:2024jpb}.

Finally, a technical remark on dominance of Dirichlet and Neumann boundary conditions.
For a $(p+1)$-form tensor potential $A_{p+1}$ in AdS$_{d+1}$, the asymptotic form of the bulk gauge field is
(see e.g.~\cite[section 2.4, equ'n (47)]{DeWolfe:2020uzb} with $p$ shifted by one)
\begin{equation}  \label{eq:bc:gauge}
    A_{p+1} \: \sim \: a \: + \: b z^{d-2p-2},
\end{equation}
for $z$ the distance to the boundary, where $a = A_{p+1}|_{\partial}$ and $b$ is determined by $*F|_{\partial}$.  (This is for $d-2p-2 \neq 0$; for $d-2p-2=0$, there is logarithmic behavior, which we will suppress as it is nonessential for the observation.)
In other words, Dirichlet boundary conditions fix $a$, and Neumann boundary conditions fix $b$.
Close to the boundary, for small $z$, the dominant boundary condition corresponds to the largest term in~(\ref{eq:bc:gauge}),
meaning for $d-2p-2 > 0$, Dirichlet is dominant, and for $d-2p-2 < 0$, Neumann is dominant.
Now, we are primarily interested in the case $p=d-1$, for which $d-2p-2 < 0$, so that Neumann is dominant,
and is the standard choice of boundary condition \cite[section 4.2]{Adams:2012th}.  Ordinarily, subdominant choices of boundary conditions for scalars are allowed if fluctuations of the leading mode cost finite action, see e.g.~\cite[section 2.1]{Klebanov:1999tb}, and for tensor field potentials if fluctuations are normalizable with respect to a symplectic form \cite{Marolf:2006nd}, \cite[sections 1-2]{Esmaeili:2021szb}.  However, we are interested in top-forms, for which there are no local fluctuations.  Hence, normalizability of fluctuations is not pertinent.  Whether the Dirichlet-boundary-condition theory exists is more nearly a question of whether the sum over flux sectors converges, which will come up again later.

\subsection{Dirichlet boundary conditions; boundary decomposition}
\label{sect:genl:dirichlet}

Consider an AdS$_{d+1}$ bulk with a gauged $(d-1)$-form symmetry,
corresponding to a $d$-form gauged tensor potential, with Dirichlet boundary conditions on that tensor potential.
The boundary CFT has 
a global $U(1)$ $(d-1)$-form symmetry\footnote{
For example, pure Maxwell theory in two dimensions is 
a physical theory with a global $(d-1)$-form (here, $1$-form) symmetry
\cite{Komargodski:2020mxz,Cherman:2020cvw,Nguyen:2021naa}.
}, hence decomposes in the sense of \cite{Hellerman:2006zs}.
Here, the universes are labelled\footnote{
More precisely, as we will explain in appendix~\ref{app:index},
there is a map from universes to elements of Rep$(U(1))$, but that map need
not be an isomorphism.  In the sums and disjoint unions we will encounter here,
$N \geq 0$.
} by $N \in {\rm Rep}(U(1)) = {\mathbb Z}$,
so that formally, 
\begin{equation}
{\cal T} \: = \: \bigsqcup_{N} {\cal T}_N,
\end{equation}
where ${\cal T}_n$ is the universe associated to index $n$.

Now, in the present case, we not only have a decomposition, but a decomposition in the presence of a background
tensor field potential for the $(d-1)$-form symmetry, namely $B_d$.  Most discussions of decomposition assume that any such background vanishes, but cases in which it is nonzero appear in
\cite{Sharpe:2019ddn}.  In such a nonzero background, the theory ${\cal T}_N$ associated to
$N \in {\rm Rep}(U(1)) \cong {\mathbb Z}$ has a topological term in its Lagrangian coupling $B_d$ and the $U(1)$ $(d-1)$-form charge $N$, of the form
\begin{equation}
     2 \pi i N \int B_d .
\end{equation}
(More generally, these factors generate phases of the form $\chi_R(U)$, where $U$ is the holonomy of $B_d$, and
$R$ is a representation of the group underlying the $(d-1)$-form symmetry, which here is $U(1)$.)
Since the values of $B_d$ are not summed over in the path integral, the resulting phase can be pulled out of the path integral, and so its effect is simply to multiply the partition function $Z({\cal T}_N) = Z_N$ by a phase.

As a result, 
we can write the partition function of ${\cal T}_N$, with this new topological term, as
\begin{equation}
\exp\left(2 \pi i  N \int B_d\right) Z_N .
\end{equation}
If we define
\begin{equation}
    p \: = \: \exp\left(2 \pi  i \int B_d \right),
\end{equation}
then the partition function of the whole
boundary theory takes the form\footnote{
In principle, there can also be additional e.g.~Euler-number factors, 
see e.g.~\cite{Hellerman:2006zs,Sharpe:2023lfk}, which for simplicity of analysis we are absorbing into the definition of $p$.
Also, convergence of this series, and its inversion, constrains the magnitude of $p$.  
Aharony-Urbach \cite[section 3.3, footnote 7]{Aharony:2024fid} interpret equation~(\ref{eq:partfn}) as a relation between asymptotic series expansions, in part to avoid such issues.
}
\begin{equation} \label{eq:partfn}
{\mathfrak Z}(p) \: = \: \sum_{N} p^N 
Z_N,
\end{equation}
where we have assumed the underlying spacetime is connected.
This is precisely the form of the grand canonical ensembles we will discuss later.
In that language, $p$ acts as a fugacity, and the $B_d$ holonomy, the log of the fugacity, acts as the chemical potential.

Furthermore, more abstractly, if we use the notation $p {\cal T}$ to mean a theory ${\cal T}$ coupled
to a (nondynamical) background holonomy $B_d$ as above\footnote{
Equivalently, tensored with an invertible field theory.
}, then the partition function~(\ref{eq:partfn}) is precisely the partition function of the disjoint union
\begin{equation}
    \bigsqcup_N p^N {\cal T}_N.
\end{equation}

\subsection{Neumann boundary conditions}  \label{sect:genl:neumann}

Consider again an AdS$_{d+1}$ bulk with a gauged $(d-1)$-form symmetry,
via a $d$-form gauged tensor potential,
but now with Neumann boundary conditions instead of Dirichlet boundary conditions on that tensor field potential.
We have argued previously that for Neumann boundary conditions, the boundary theory
has a gauged $(d-1)$-form symmetry.  Such a theory does not decompose, but rather, the gauging
`undoes' the decomposition in the sense of \cite{Sharpe:2019ddn}.

More generally, as discussed in \cite{Sharpe:2019ddn},
given a QFT with a global $(d-1)$-form symmetry, 
gauging that symmetry selects out one of the universes of the decomposition.
Which universe is selected depends upon a choice of theta angle for the $(d-1)$-form symmetry.
That theta angle can be described in this context as a topological term
\begin{equation}
-2 \pi i N_0 \int_{\partial} C_d.
\end{equation}
(See also \cite[around equ'n (1.5)]{Kutasov:1999xu} for a discussion
of such boundary couplings.  Note in particular that the presence of this term modifies the boundary variation of $C_d$, so that the Neumann boundary condition becomes $*F \propto N_0$ on the boundary, where locally
$F = d C_d$.)
The resulting boundary theory will just be
${\cal T}_{N_0}$,
for a single value of $N_0$.

In section~\ref{sect:genl:changebc}, 
we will discuss how changing boundary conditions from Dirichlet to Neumann
can be understood in the boundary theory as gauging the global $(d-1)$-form symmetry, and the role of the topological term above.

\subsection{Changing boundary conditions}
\label{sect:undoing}   \label{sect:genl:changebc}

Previously we have argued that for AdS$_{d+1}$ with a gauged $d$-form tensor potential $C_d$,
\begin{itemize}
    \item For Dirichlet boundary conditions, the boundary theory has a global $(d-1)$-form symmetry and so decomposes into a disjoint union of the form
    \begin{equation}
        \bigsqcup_N p^N {\cal T}_N,
    \end{equation}
    and
    \item for Neumann boundary conditions, the boundary theory has a gauged $(d-1)$-form symmetry, and so should see only one of the universes of the decomposition in the Dirichlet case, namely
    ${\cal T}_N$ for a single $N$.
\end{itemize}
In this section we will outline formally how a change in boundary conditions can be accomplished by a discrete Laplace transform.

Recall that the boundary global 
symmetry is the residue on
the boundary of the bulk gauge transformations of $C_d$, as reviewed earlier. 
Gauging the boundary $U(1)$ $(d-1)$-form symmetry
corresponds to promoting $C_d|_{\partial} = B_d$ to a dynamical
field.  Since it is a top-form, this gauging can be realized as an ordinary
integration over the gauge-invariant observable
\begin{equation}
\sigma \: = \:\int_{\partial} C_d |_{\partial} \: = \:  \int_{\partial} B_d.
\end{equation}

As noted in \cite{Sharpe:2019ddn},
the result of gauging a $(d-1)$-form symmetry
is a specific universe, dictated by the choice of theta angle for
the $(d-1)$-form symmetry.  Here, that theta angle term is the
topological term
\begin{equation} \label{eq:topterm}
- 2 \pi i N_0 \int_{\rm AdS} F_{d+1} \: = \: 
- 2 \pi i N_0 \int_{\partial} C_d |_{\partial}.
\end{equation}

Recall that formally the partition function of the boundary theory with Dirichlet boundary
conditions can be written~(\ref{eq:partfn}), namely
\begin{equation}
    {\mathfrak Z}(p) \: = \:  \sum_{N=0}^{\infty} p^N Z_N,
\end{equation}
with $p = \exp(2 \pi i \sigma)$.  Gauging the $(d-1)$-form symmetry, meaning integrating over
values of $\sigma$ with the topological term~(\ref{eq:topterm}), is then realized by the ordinary integral\footnote{
As noted earlier and in e.g.~\cite[section 3.3]{Aharony:2024fid}, convergence of the series ${\mathfrak Z}(p)$ is not always guaranteed.  For such cases this argument is merely formal.
}
\begin{eqnarray}
    \int_0^1 d \sigma \, \exp(- 2 \pi i N_0 \sigma) \, {\mathfrak Z}(p)
    & = &
    \oint \frac{dp}{2\pi i} p^{-N_0-1} \, {\mathfrak Z}(p),
    \\
    & = & Z_{N_0},  \label{eq:invtrans}
\end{eqnarray}
where the $\exp(-2\pi i N_0 \sigma)$ factor is due precisely to the topological term.
(See for example \cite{Eberhardt:2021vsx,Eberhardt:2021jvj,Aharony:2024fid,Knighton:2024pqh} for a discussion of this transform in the context of
AdS$_3$/CFT$_2$; see also e.g.~\cite{Kaidi:2022cpf}, \cite[section 2.2]{Lin:2025oml} for analogues in SymTFT.)
Thus, in this language, we see explicitly at the level of partition functions that gauging the
$(d-1)$-form symmetry gives the partition function of a single universe ${\cal T}_{N_0}$.

More to the point, if we interpret~(\ref{eq:partfn}) as a discrete Laplace transform and
the gauging~(\ref{eq:invtrans}) as its inverse, then changing Dirichlet to Neumann boundary conditions can be understood in terms of Laplace transforms of partition functions.

We also observe that converting Neumann to Dirichlet boundary conditions, i.e.~summing over values of $N$, is gauging the $(-1)$-form symmetry Rep$(U(1)) \cong {\mathbb Z}$.  Overall, the structure here is, in some ways, a mirror of the
structure described in total instanton restriction in two-dimensional abelian gauge theories in
\cite{Perez-Lona:2025add}, where there was a global ${\mathbb Z}$ one-form symmetry, with quantum dual a Rep$({\mathbb Z}) \cong U(1)$ $(-1)$-form symmetry.  We summarize the comparison in 
table~\ref{table:compare-abel}.

\begin{table}[h]
\begin{center}
\begin{tabular}{ccc}
Property & 2d abelian gauge theory & AdS/CFT \\ \hline
$(d-1)$-form symmetry, background & ${\mathbb Z}^{(1)}$, $m$ & $U(1)^{(d-1)}$, 
$\sigma$
\\
$(-1)$-form symmetry, background & $U(1)^{(-1)}$, $\theta$ &
${\mathbb Z}^{(-1)}$, $N$
\\
Gauge $(-1)$-form symmetry & integrate over $\theta$ & sum over $N$
\\
Gauge $(d-1)$-form symmetry & $\sum_m \exp(-i m \theta_0)$ &
$\int d \sigma \exp(-2 \pi i \sigma N_0)$
\end{tabular}
\caption{\label{table:compare-abel} Comparison of 
symmetries in 2d abelian gauge theory in total instanton restriction
\cite{Perez-Lona:2025add} and the AdS/CFT examples in
this paper.
}
\end{center}
\end{table}

\subsection{Decomposition versus ensembles}  \label{sect:genl:ensembles}

So far we have discussed why boundary CFTs of AdS$_{d+1}$ theories with
Dirichlet boundary conditions on $d$-form gauged tensor potentials results in a boundary CFT that decomposes.
Some readers might want to interpret this structure in terms of
ensemble averages on the boundary, 
in the sense of e.g.~JT gravity, rather than a decomposition.
In this section we will review the distinction.

Decomposition and ensembles are compared and contrasted in detail in
\cite[section 6]{Sharpe:2023lfk}.  In both cases, one has a family of
theories, with different weightings (probability densities in the
case of ensembles, and dilaton shifts and area counterterms in the
case of decomposition).  As a result, on a connected spacetime, both
have correlation functions of the form
\begin{equation}
\langle {\cal O}_1 \cdots {\cal O}_n \rangle \: = \:
\sum_R \rho(R) \langle {\cal O}_1 \cdots {\cal O}_n \rangle_R,
\end{equation}
where $\rho(R)$ denotes the factor (probability density or dilaton shift)
associated with theory $R$, and $\langle \cdots  \rangle_R$ denotes a correlation
function computed in theory $R$.
Similarly, for example, in mirrors of decomposition, one often finds
fields that closely resemble the stochastic parameters of SYK,
see for example the field $\Upsilon$ appearing in the gerbe mirrors discussed in \cite{Pantev:2005zs}.

However, decomposition and ensembles are different concepts, and one way
to understand the distinction is to work on a spacetime which is not connected:
\begin{itemize}
\item In an ensemble, there is one fixed sum over the different theories,
independent of the number of connected components of spacetime,
with spacetime-independent probabilities,  see e.g.~\cite{Saad:2018bqo,Saad:2019lba,Stanford:2019vob}, \cite[section 1]{Goel:2020yxl},
\item In a decomposition, one sums over all universes on each component
of the spacetime, with spacetime-dependent factors resulting from tensoring with
invertible field theories (e.g.~universal Euler-number and Euler-number-like counterterms) \cite{Sharpe:2023lfk}.  (See also \cite{Benini:2022hzx} for similar boundary factorization under different circumstances.)
\end{itemize}
In equations, given a collection of theories $\{ {\cal T}_i \}$,
on a spacetime with components $\{ \Sigma_1, \Sigma_2 \}$,
\begin{itemize}
\item The partition function of an ensemble has the form
\begin{equation} \label{eq:z:ensemble}
\sum_i \rho_i \, Z(\Sigma_1, {\cal T}_i ) \, Z( \Sigma_2, {\cal T}_i ),
\end{equation}
where $\rho_i$'s are $\Sigma$-independent probabilities (compare e.g.~\cite[equ'n (12)]{Saad:2019lba}),
\item whereas in a decomposition, the partition function has the form
\begin{equation} \label{eq:z:decomp}
\left( \sum_i \rho(\Sigma_1)_i \, Z(\Sigma_1, {\cal T}_i) \right)
\left( \sum_j \rho(\Sigma_2)_j \, Z(\Sigma_2, {\cal T}_j) \right),
\end{equation}
where the $\rho(\Sigma)$ are $\Sigma$-dependent contributions resulting from tensoring with invertible field theories.  In two dimensions these are described as e.g.~Euler counterterms and dilaton shifts, normalized in a CFT so as to describe integer state multiplicities.
\end{itemize}

At a more basic level, the distinction between decomposition and ensembles is whether the boundary theory is local (which decomposition ordinarily assumes, and implies that partition functions factorize), or multilocal (as one would expect if wormholes connect different boundary components).

Later in section~\ref{sect:decomp-vs-ensemble} we will study the distinction in the case of AdS$_3$/CFT$_2$, and by studying disconnected boundary components, we will confirm that the boundary theory exhibits decomposition, not ensembles.

\section{AdS$_3$ / CFT$_2$ and tensionless strings}  \label{sect:tensionless}

In this section we consider the case of AdS$_3$ with 2-form tensor potential given by the NS-NS 2-form $B_{\mu \nu}$.  Specifically, 
we primarily focus on the case of strings on AdS$_3 \times S^3 \times T^4$,
with one unit of NS 5-brane charge, a.k.a.~tensionless strings (see e.g.~\cite{Gaberdiel:2018rqv,Eberhardt:2018ouy,Eberhardt:2019ywk,Giribet:2020mkc}).
The AdS bulk theories are described in perturbative worldsheet string theory by a
WZW model on the supergroup\footnote{
See for example \cite[section 4, appendix E]{Eberhardt:2018ouy} for a discussion of the relation between the $PSU(1,1|2)$ and $SL(2,{\mathbb R})$ descriptions.  Briefly, from \cite[equ'n (4.1)]{Eberhardt:2018ouy}, \cite{Berkovits:1999im,Gotz:2006qp,Bars:1990hx}, for $k \geq 2$,
\begin{equation}
    \mathfrak{psu}(1,1|2)_k \: = \: \mathfrak{sl}(2,{\mathbb R})_{k+2} \oplus \mathfrak{su}(2)_{k-2} \oplus ({\rm fermions}),
\end{equation}
so that for $k \geq 2$, this can also be partly described in terms of an $SL(2,{\mathbb R})$ WZW model, as one would expect for AdS$_3$. 
} $PSU(1,1|2)$ at level $k = Q_5 = 1$ (together with the twisted $T^4$ and ghosts), typically via the formalism of \cite{Berkovits:1999im}.
We will review results from the literature on tensionless strings, and discuss how they are interpreted in the language of decomposition.

\subsection{Boundary conditions}

We begin by comparing results from the tensionless strings literature on boundary
conditions, briefly specializing the general setup described in section~\ref{sect:genl}.  
As discussed in e.g.~\cite{Eberhardt:2020bgq,Eberhardt:2021vsx,Eberhardt:2021jvj},
\cite[section 3]{Aharony:2024fid}, (see also \cite{Kutasov:1999xu,Giveon:2001up,Kim:2015gak} for $Q_5 =k \geq 2$), 
there are two natural boundary conditions:
\begin{itemize}
    \item Dirichlet boundary conditions on $B_2$.  For reasons we shall discuss in section~\ref{sect:ads3:gce}, in the special case of tensionless strings, this can also be described as fixing the string coupling at the boundary.  In this case,
    as expected from section~\ref{sect:genl},
    the partition function of the boundary CFT is described
    as a grand canonical ensemble \cite{Eberhardt:2020bgq,Eberhardt:2021jvj,Eberhardt:2021vsx,Aharony:2024fid,DeLange:2018wbz,Knighton:2024pqh,Dei:2024sct,Benizri:2025bok}
    \begin{equation}
    {\mathfrak Z}(p) \: = \: \sum_{N=0}^{\infty} p^N Z_N,
    \end{equation}
    matching the form described previously, where here each theory ${\cal T}_N$, with partition function $Z_N$, is a sigma model with target\footnote{
    The reference \cite{Chakraborty:2025nlb} has suggested the target is a deformation of the symmetric product.  For our purposes, it will not be relevant whether the target is exactly a symmetric product or merely a deformation thereof.  For simplicity, we will usually speak of symmetric products going forward, but nothing in our analysis is wedded to that interpretation specifically.
    } Sym$^N T^4$.

    \item Neumann boundary conditions on $B_2$.  This fixes the number of fundamental strings to be $N$.  The bulk theory with $N$ units of F1 (fundamental string) charge is dual to boundary theory ${\cal T}_N = {\rm Sym}^N T^4$ for a fixed value of $N$ (and $k=1$).
\end{itemize}

The references listed also 
discuss how the two partition functions above are related by a discrete Laplace transform:
\begin{equation}
{\mathfrak Z}(p) \: = \: \sum_N p^N Z_N,
\: \: \:
Z_N \: = \: \oint \frac{dp}{2\pi i} \frac{1}{p^{N+1}} {\mathfrak Z}(p),
\end{equation}
in the same form as we reviewed in section~\ref{sect:genl:changebc}.

In the special case of AdS$_3$/CFT$_2$ and tensionless strings, one can provide worldsheet realizations of the $(d-1)$-form-symmetry gauging described in passing from Dirichlet to Neumann boundary conditions.
The worldsheet coupling of $\sigma$ is through the interaction
 \cite[equ'n (5.21)]{Eberhardt:2021jvj}
\begin{equation}
2 \pi i \sigma \int_{\Sigma} I,
\end{equation}
which, in the special case of $k=1$ (tensionless strings),
can also be written \cite[equ'n (3.37)-(3.38)]{Eberhardt:2020bgq}
\begin{equation}
2 \pi i \sigma \int \gamma^* \omega,
\end{equation}
for $\gamma$ the covering map and $\omega$ the unit-normalized boundary volume form.
(This is described as the pullback of a closed 2-form on spacetime in
\cite[equ'ns (4.42)-(4.43)]{Dei:2024sct}.)
Summing over worldsheets, the full weight is
\begin{equation}  \label{eq:str--count}
\exp\left( 2 \pi i \sigma \left( \sum_{\rm worldsheets} {\rm deg}\, \gamma
- N_0 \right) \right),
\end{equation}
and the integral over $\sigma$ forces the total winding number to equal
$N_0$.

\subsection{Checking the decomposition prediction}

We have previously argued that, in general terms, the boundary theory of AdS$_{d+1}$ with Dirichlet boundary conditions has a $(d-1)$-form symmetry, and so should decompose.
In this section, we will check two predictions of decomposition in the case of AdS$_3$/CFT$_2$ and tensionless strings:
\begin{itemize}
    \item The boundary theory has multiple dimension-zero operators, and
    \item the partition function is that of a disjoint union.
\end{itemize}
In both cases we will describe how known results for tensionless strings confirm the predictions.

\subsubsection{Multiple dimension-zero operators}

First, we consider multiple dimension-zero operators.
One of the hallmarks of decomposition in a CFT is the presence
of multiple dimension-zero operators, beyond the identity
\cite{Hellerman:2006zs}.  As discussed in \cite{Hellerman:2006zs},
this also implies a violation of cluster decomposition.
Decomposition solves this problem:  each of the separate universes
satisfies cluster decomposition separately, leaving the violations of cluster 
decomposition in the disjoint union of theories ultimately toothless.

In AdS$_3$/CFT$_2$, it is relatively well-known that there
are multiple dimension-zero operators on the boundary, see for example \cite[section III]{Benizri:2025bok} for an extensive discussion of such operators.
The prototype is an operator $I$, which is defined via
a worldsheet\footnote{
For details of the dictionary between worldsheet WZW model computations,
bulk AdS$_3$ computations, and boundary CFT computations,
see for example \cite[section 3.2]{deBoer:1998gyt}, \cite{Maldacena:2000hw,Maldacena:2000kv},
\cite[sections 3-4]{Maldacena:2001km}.
} theory for a WZW model in
\cite[equ'n (4.18)]{Kutasov:1999xu}.

The presence of multiple dimension-zero operators, and corresponding violation of
cluster decomposition, was noted in e.g.~\cite{Giveon:2001up,Kim:2015gak}.  Later authors
interpreted it in terms of a statistical-mechanical 
ensemble (see e.g.~\cite{Kim:2015gak,Eberhardt:2021vsx,Eberhardt:2020bgq,Eberhardt:2021jvj}), and more specifically, a disjoint
union \cite{Eberhardt:2021jvj,Benizri:2025bok}.  Part of the purpose of this work is to elaborate
on the latter interpretation, by interpreting the boundary theories in terms of decomposition.

\subsubsection{Grand canonical ensembles}  \label{sect:ads3:gce}

Next, we turn to partition functions.  
On a connected spacetime, the partition function of a decomposing theory is a sum,
where each summand is the partition function of a constituent universe.  In this section we will verify that boundary partition functions of AdS$_3$ have this form, reviewing and extending
a claims of \cite{Eberhardt:2021jvj,Benizri:2025bok}.

Specifically, we will describe how
the grand canonical ensemble
partition functions of e.g.~\cite{Eberhardt:2020bgq,Eberhardt:2021jvj,Eberhardt:2021vsx,Aharony:2024fid,DeLange:2018wbz,Knighton:2024pqh,Dei:2024sct,Benizri:2025bok} can be interpreted as the partition functions
of disjoint unions, as predicted by decomposition, specializing and elaborating the general remarks we made earlier in section~\ref{sect:genl:dirichlet}. 

For fixed chemical potential at the boundary, 
the boundary partition function is described as a grand canonical
ensemble
\begin{equation}
{\mathfrak Z}(p) \: = \: \sum_{N=0}^{\infty} p^N Z_N,
\end{equation}
where here $Z_N$ is the partition function of a sigma model with
target Sym$^N M$ for $M$ a four-manifold, either $T^4$ or K3.
Now, $p = \exp(2 \pi i \sigma)$ for a complex $\sigma$, appearing in the worldsheet theory as the coupling constant for a marginal operator identified with the zero mode of the dilaton vertex operator\footnote{
For the case of tensionless strings ($k=1$), and boundaries of $\chi \neq 0$, this vertex operator is
of the form
$\sqrt{h} R(h)$ for $R(h)$ the Ricci scalar computed from a worldsheet metric $h$, obtained as the pullback from the AdS conformal boundary $\partial$.  For more general $k$, the same role is
played by the operator $I$ \cite[equ'n (4.18)]{Kutasov:1999xu}, which is sourced both by $\sigma$, see
\cite[equ'n (5.21)]{Eberhardt:2021jvj}, and also by the dilaton zero mode,
see \cite{Giveon:2001up}.
}.  In this language, the real part of $\sigma$ is
\begin{equation}
    \int_{\partial} B_2
\end{equation}
(see e.g.~\cite[equ'ns (4.42)-(4.43)]{Dei:2024sct} for the worldsheet $B$ field coupling),
and for $\chi(\partial) \neq 0$, the imaginary part of $\sigma$ is fixed by the string coupling $g_{\rm string}$.  
(In other words, both the $B$ field holonomy and the string coupling are realized by the same worldsheet vertex operator, and so they appear on equal footing.  In effect, there are two chemical potentials for a single conserved charge, $N$.)
In terms of the complexified $\sigma$ and complexified string coupling $g_{\rm string}$, $p$ is written in \cite[section 5.4, equ'n (5.20)]{Eberhardt:2021jvj},
\cite[equ'n (3.16)]{Aharony:2024fid},
\cite[section 4.3]{Knighton:2024pqh},
\cite[equ'n (28)]{Benizri:2025bok} 
as\footnote{
If one restricts to real $\sigma$ and real $g_{\rm string}$, one could 
equivalently write
\begin{equation}
    p \: = \: \exp(2 \pi i \sigma) \, g_{\rm string}^{-\chi},
\end{equation}
which might help to clarify the interpretation.  (Compare e.g.~\cite[equ'n (5.14)]{Knighton:2024pqh}.)
}
\begin{equation}
p \: = \: 
\exp(2 \pi i \sigma) \: = \:
g_{\rm string}^{-\chi},
\end{equation}
where $\chi$ is the Euler characteristic of the two-dimensional AdS$_3$ conformal boundary,
in cases where $\chi \neq 0$.

Now, factors of $\exp(2\pi i \sigma)$ and $g_{\rm string}^{-\chi}$ can be absorbed into a quantum field theory,
as local counterterms.  For example, given any two-dimensional quantum field theory,
we are always free to add trivial counterterms of the form
\begin{equation}
\int d^2 x \sqrt{g} \, \left( a +  b R/ 4\pi \right),
\end{equation}
where $a$, $b$ are constants and $R$ the Ricci scalar.
Doing so multiplies the partition function by factors
\begin{equation}
\exp( a A + b \chi),
\end{equation}
where $A$ is the area of the space on which the quantum field theory is defined.
Thus, here, to absorb a factor of $g_{\rm string}^{- N \chi}$ into the partition function of the theory on the conformal boundary, we add a local counterterm
\begin{equation}
    - \frac{N}{4\pi} \int d^2 x \, \sqrt{g} R \ln g_{\rm string}
\end{equation}
to the action.  Similarly, we can absorb factors of the form $\exp(2 \pi i N \sigma)$ by adding a topological
term for the nondynamical $B$ field, of the form
\begin{equation}
    2 \pi i  N \int  B.
\end{equation}
Since the path integral does not integrate over values of $B$, and the term above is constant for all contributions to the path integral, it simply generates a multiplicative factor in the partition function.
(This is an example of what is described more formally as tensoring with an invertible field theory.)

As a result, we can define $p^N {\cal T}_N$, for quantum field theory ${\cal T}_N$, to be a slightly different quantum field theory with some local counterterms added, and the partition function of ``$p^N {\cal T}_N$''
is then $p^N$ times the partition function of ${\cal T}_N$:
\begin{equation}
    Z\left( p^N {\cal T}_N \right) \: = \: p^N Z( {\cal T}_N ) \: = \: p^N Z_N.
\end{equation}
(Such multiplicative factors on universes are a standard feature
of decomposition, see for example \cite{Hellerman:2006zs} or 
\cite{Sharpe:2023lfk} for a more recent detailed analysis.)

Putting this together, we can interpret the grand canonical ensemble ${\mathfrak Z}(p)$
as the partition function of the disjoint union
\begin{equation}
\bigsqcup_{N=0}^{\infty} p^N {\cal T}_N,
\end{equation}
where ${\cal T}_N$ denotes the sigma model with target Sym$^N M$,
and multiplication by $p^N$ indicates tensoring with an invertible field
theory defined by e.g.~an Euler counterterm.

With this definition, on a connected boundary, we have immediately that
\begin{equation}
Z\left( \bigsqcup_{N=0}^{\infty} p^N {\cal T}_N \right) \: = \:
\sum_{N=0}^{\infty} p^N Z( {\cal T}_N) \: = \:
\sum_{N=0}^{\infty} p^N Z_N \: = \:
{\mathfrak Z}(p).
\end{equation}
Thus, we can interpret the grand canonical ensemble partition functions
as partition functions of a decomposition.

\subsection{Boundary factorization in AdS$_3$/CFT$_2$}
\label{sect:decomp-vs-ensemble}

In section~\ref{sect:genl:ensembles} we compared
decomposition and ensembles in the sense of JT gravity, through the structure of their partition functions.

In the present case of AdS$_3$/CFT$_2$, the partition function is known to factorize between boundary components,
confirming that we are seeing a local QFT, hence a decomposition, and not an ensemble, a result anticipated in \cite[section 5.2]{Eberhardt:2020bgq}.
Specifically,
the grand canonical
partition function factorizes\footnote{
At least to all orders in string perturbation theory \cite[sections 6.3, 7.1]{Eberhardt:2021jvj}.  It was suggested in \cite[section 3.3, footnote 12; section 3.5]{Aharony:2024fid} that the factorization should be exact, holding both perturbatively and nonperturbatively.
} in the form 
\cite[equ'n (5.44)]{Eberhardt:2021jvj},
\cite[equ'n (5.6)]{Eberhardt:2020bgq}
\begin{equation}
{\mathfrak Z}^{(1)}(\sigma_1) \, {\mathfrak Z}^{(2)}(\sigma_2),
\end{equation}
where ${\mathfrak Z}^{(i)}(\sigma_i)$ is the grand canonical partition function for
the theory on boundary component $i$.  
As each grand canonical partition function
is a sum over contributions from individual theories,
this partition function
is in precisely the form of decomposition, equation~(\ref{eq:z:decomp}),
but not an ensemble, which is equation~(\ref{eq:z:ensemble}).

This is the factorization that \cite{Maldacena:2004rf} found puzzling from the bulk side.
Here, it follows because the worldsheet theory localizes on covers of the boundary \cite[section 5]{Eberhardt:2021jvj}, so that the boundary CFT is a local QFT, and each factor ${\mathfrak Z}^{(i)}(\sigma_i)$ is a full sum over universes.

That said, 
Eberhardt \cite[equ'n (6.18)]{Eberhardt:2021jvj}
goes on to perform a Fourier transform which is speculated to 
link to classical wormholes.  The result of the transform,
for a two-boundary wormhole case in AdS$_3$, 
has the form
\begin{equation}
\sum_{N=0}^{\infty}
p^N Z^{(1)}_N \, Z^{(2)}_N,
\end{equation}
which has the form of an ensemble~(\ref{eq:z:ensemble}), 
and not a decomposition~(\ref{eq:z:decomp}). 
However, since this fixes the flux difference
between the two boundaries, it is not a local condition on the
boundary components.
In more detail, since there are two boundary components, there are two separate $U(1)$ $(d-1)$-form symmetries with backgrounds $\sigma_1$, $\sigma_2$. Eberhardt changes variables to a total $\sigma = \sigma_1 + \sigma_2$ and a relative $\theta$ and integrates over $\theta$, which gauges the antidiagonal symmetry with vanishing theta angle~(\ref{eq:topterm}), projecting onto $N_1 = N_2$, leaving the weight $\exp(2 \pi i \sigma N)$, at least for $\sigma$ satisfying the constraint given in
\cite[equ'n (6.19)]{Eberhardt:2021jvj}.
This is a Neumann boundary condition for the relative $\theta$, and Dirichlet boundary condition for $\sigma$.  This is a non-local gauging that couples the boundaries through one zero mode.
For these reasons, we do not interpret \cite[equ'n (6.18)]{Eberhardt:2021jvj} as contradicting our
interpretation as decomposition.

In passing, wormhole (non)contributions to partition functions were also recently discussed in \cite{Boruch:2026lzg}, from a different perspective.

\subsection{Decomposition versus $\alpha$-states}

For completeness, we should also distinguish decomposition from the $\alpha$-states discussed in
e.g.~\cite{Marolf:2020xie,Coleman:1988cy,Giddings:1988cx}.  
The analysis is closely related to that distinguishing decomposition from ensembles, so we shall be brief.

In the language of Marolf-Maxfield \cite{Marolf:2020xie}, 
the boundary-creating operators $\widehat{Z[J]}$ commute \cite[equ'n (2.16)]{Marolf:2020xie}, 
their common eigenstates are the $\alpha$-states $| \alpha \rangle$ with
\cite[equ'n (2.17)]{Marolf:2020xie}
\begin{equation}
    \widehat{Z[J]} | \alpha \rangle \: = \: Z_{\alpha}[J] | \alpha \rangle,
\end{equation}
and correlation functions are of the form \cite[equ'n (2.22)]{Marolf:2020xie}
\begin{equation}
    \sum_{\alpha} p_{\alpha} Z_{\alpha}[J_1] \cdots Z_{\alpha}[J_n].
\end{equation}
This is the same structure of correlation functions as an ensemble,
and as already explained, the structure of the partition functions in both decomposition
and also in the conformal boundary theory of AdS$_3$ with Dirichlet boundary conditions is different -- one has a separate sum for each component of the boundary, instead of one common sum.

In other words, factorization of boundary partition functions implies that the boundary theory sits in a single $\alpha$-state, as has been remarked elsewhere (see e.g.~\cite{Gesteau:2020wrk}, \cite[section 1]{Knighton:2024ybs}).
Hence, the Hilbert space of baby universe states is one-dimensional,
consistent with McNamara-Vafa \cite{McNamara:2020uza}.

\subsection{Bulk duals of boundary TPOs}

As the boundary CFT exhibits a decomposition, it contains topological
point operators (TPOs), denoted $U_{\sigma}$, associated to the global $(d-1)$-form symmetry.
Integrals of these TPOs form projection operators,
\begin{equation}
    P_N \: = \: \int_0^1 d \sigma\, \exp(-2\pi i N \sigma) \, U_{\sigma},
\end{equation}
projecting onto each universe.  It is natural to ask what are the
bulk duals of these boundary TPOs.

A natural guess would be that the bulk duals are
D$(-1)$-branes, which become topological operators on the boundary
as in e.g.~\cite[section III.A]{Yu:2024jtk}.  However, ordinary D-instantons couple to
$C_0$ and so do not measure string number, suggesting this guess is not quite
correct.  

We are going to make a slightly different suggestion.
Briefly, we will propose that the bulk dual of a TPO 
\begin{equation}
U_{\sigma} \: = \: 
    \exp\left( 2 \pi i \sigma \hat{N} \right) \: = \: p^{\hat{N}},
\end{equation}
with $\hat{N}$ the F1 flux through $S^3 \times T^4$,
is of the form
\begin{equation}
    \exp\left( 2 \pi i \sigma *_3 h_3 \right),
\end{equation}
for $h_3$ the curvature of the NS-NS 2-form in AdS$_3$.

To understand the bulk dual, we will follow the analysis of 
\cite[appendix A.d]{Apruzzi:2022rei}, which constructs bulk operators which become (topological) symmetry operators on the boundary.
We will briefly review their construction and apply it to the present case, and then we will compare to the implications of \cite[section 3]{Heckman:2024oot}. 
(For completeness, some other recent references relating symmetry and holography include
\cite{Heckman:2024obe,Gutperle:2024vyp,Cvetic:2025kdn,Heckman:2025isn,Heckman:2025lmw}.)

Suppose one has a gauged\footnote{
To match our conventions in section~\ref{sect:genl}, we have shifted $p$ by $1$ relative to the conventions of
\cite[appendix A.d]{Apruzzi:2022rei}.  Similarly, we have also changed $1/g^2$ to $2\pi$.
} $p$-form symmetry with a $(p+1)$-form tensor potential $A_{p+1}$, in a $(d+1)$-dimensional theory, here AdS$_{d+1}$.  Treating the radial direction as time, and following 
\cite[appendix A.d]{Apruzzi:2022rei}, we define a Gauss constraint by $G_A$ constructed as the derivative of the Lagrangian with respect to the time component of $A_{p+1}$.  In other words, writing
$A_{p+1} = \tilde{A}_{p+1} + dt \wedge A_{p}^0$, 
\begin{equation}
    G_A \: = \: \frac{ \delta L}{\delta A^0_{p}}.
\end{equation}
Since the kinetic term for $A_{p+1}$ depends upon $A^0_{p}$ only through the combination
\begin{equation}
    \partial_t \tilde{A}_{p+1} \: - \: d A^0_{p},
\end{equation}
we see that $G_A$ is related to the canonical momentum $\Pi$,
\begin{equation}
    \Pi \: = \: \frac{\delta L}{\delta ( \partial_t \tilde{A}_{p+1}) },
\end{equation}
by $G_A = (-)^{p+1} \, d \Pi$ (where the sign is taken from \cite[equ'n (A9)]{Apruzzi:2022rei}), and the exterior derivative is along a timeslice.  

Gauge transformations $A_{p+1} \mapsto A_{p+1} + d \lambda_{p}$ are generated by the operator
\begin{equation} \label{eq:gen}
    \exp\left( 2 \pi i \int_{W_d} \lambda_{p} \wedge G_A \right)
\end{equation}
for $W_d$ a constant-radius slice of AdS$_{d+1}$.  Following \cite[appendix A.d]{Apruzzi:2022rei}, if we specialize to a singular gauge transformation
$\lambda_{p}$ defined by $d \lambda_{p} = \sigma \delta(M_{d-p-1})$ where $M_{d-p-1} = \partial X_{d-p}$, $M_{d-p-1} \subset W_d$,
then we can write the generator~(\ref{eq:gen}) as \cite[equ'ns (A12)-(A13)]{Apruzzi:2022rei}
\begin{equation} \label{eq:symmop:p}
    \exp\left( 2 \pi i \int_{W_d} \lambda_{p} \wedge G_A \right) 
    \: = \:
    \exp\left( 2 \pi i \sigma \int_{X_{d-p}} G_A \right) 
    \: = \: 
    \exp\left( 2 \pi i (-)^{p+1} \sigma \int_{M_{d-p-1}} \Pi \right).
\end{equation}

Next, before applying to the present case, we review the interpretation of the resulting operators.
For simplicity we assume the action for $A_{p+1}$ has the form
\begin{equation}
    \int F_{p+2} \wedge * F_{p+2},
\end{equation}
so that $\Pi \propto * F_{p+2}$.
\begin{itemize}
    \item Bulk: Since $\Pi$ is proportional to the restriction of $* F_{p+2}$ to the slice,
    we see that the operator~(\ref{eq:symmop:p}), codimension $p+2$ in the bulk, is the electric symmetry operator 
    \begin{equation}
        \exp\left(2 \pi i \sigma  \int *F_{p+2} \right)
    \end{equation}
    of a pure gauge theory.
    \item Boundary: The Gauss constraint\footnote{
    In the case $p=0$, i.e.~ordinary
    electromagnetism, $\Pi \propto *F$ so the Gauss constraint implies $d*F = 0$ hence $\partial_i F^{0i} = 0$, or
    more simply $\nabla \cdot \vec{E} = 0$, thus the name.
    } $G_A = 0$ implies $d \Pi|_{W_d} = 0$, 
    so along the boundary the operator~(\ref{eq:symmop:p}) is topological and codimension $p+1$, and is a  symmetry operator associated to the $p$-form symmetry with connection $A_{p+1}$.
    In the bulk $\Pi$ is closed away from charged branes and $\int_M \Pi$ is unchanged only under deformations of $M_{d-p-1}$ that do not cross a charged brane.
\end{itemize}
Finally, charged objects (in the sense of \cite[equ'n~(15)]{Apruzzi:2022rei}) are described in
the form
\begin{equation}
    \exp\left( 2 \pi i q \int_{\tilde{M}_{p+1}} A_{p+1} \right),
\end{equation}
where $\tilde{M}_{p+1}$ extends radially and intersects the boundary.  

Now, let us apply this to the present case, where $p+1 = d$, $d=2$, and $A_{p+1} = B_2$, the NS-NS 2-form, or at least its reduction to AdS$_3$.  We take the action for $B_2$ to be proportional to
\begin{equation}
    \int_{{\rm AdS}_3} h_3 \wedge *_3 h_3,
\end{equation}
where $h_3 = d B_2$ along AdS$_3$ (written in lowercase to distinguish it from the ten-dimensional curvature $H_3$).  Then,
\begin{equation}
    \Pi \: \propto \: *_3 h_3.
\end{equation}
Note also that
\begin{equation}  \label{eq:chargeintegral}
    \int_{S^3 \times T^4} \exp(-2\Phi) *_{10} H_3 \: = \: V e^{-2\Phi} *_3 h_3 \propto \Pi,
\end{equation}
where $V$ is the volume of the 7-manifold $S^3 \times T^4$.
Thus, the momentum $\Pi$ is (after suitable normalization) the F1 charge, with eigenvalues we have denoted $N$.
As a result\footnote{
Strictly speaking, to obey $M_{d-p-1} = \partial X_{d-p}$, we cannot take $M_{d-p-1}$ to be a single point, but 
we could take $M_{d-p-1}$ to be a difference of two points, $x-y$, in which case
the 
symmetry generator is 
\begin{equation}
    \exp(2 \pi i \sigma (\Pi(x) - \Pi(y))).
\end{equation}
The corresponding single-point generator above is not quite the generator of a gauge transformation, but rather is the symmetry generator of the global symmetry.
}, the bulk
symmetry operator is
\begin{equation}
    \exp\left( 2 \pi i \, \sigma \Pi \right) \: = \: 
    \exp\left( 2 \pi i \sigma \hat{N} \right),
\end{equation}
(where $\hat{N}$ is the number operator)
when $M_0 (= M_{d-p-1})$ is one point.
Bulk operators of this form are therefore the AdS duals to the topological point operators (TPOs) of the
decomposing boundary theory, 
\begin{equation}
    U_{\sigma} \: = \: 
    \exp\left( 2 \pi i \sigma \hat{N} \right) \: = \: p^{\hat{N}},
\end{equation}
from the analysis of \cite{{Apruzzi:2022rei}}.

In other words, the bulk dual of a TPO is a flux operator that
wraps all of $S^3 \times T^4$, and is pointlike in AdS$_3$.
On the worldsheet,
the dimension-zero boundary CFT operator, distinct from the identity,
whose eigenvalues label
the universes is the $I$ operator of 
\cite[equ'n (4.18)]{Kutasov:1999xu},
\cite[equ'n (3.11)]{Giveon:2001up},
which \cite{Giveon:2001up} identifies with the zero-momentum dilaton vertex operator, and which measures the number of strings \cite{Kutasov:1999xu,Giveon:2001up} (for $k=1$, the degree of the covering map, as in~(\ref{eq:str--count})).

Finally, the charged objects in this case, in the language of \cite{{Apruzzi:2022rei}}, 
are of the form
\begin{equation}
    \exp\left( 2 \pi i \int_{M_2} B_2 \right),
\end{equation}
where $M_2$ extends radially.  This would appear to correspond to a fundamental string extending to the AdS$_3$ boundary, or at least a model thereof in the general framework of \cite{{Apruzzi:2022rei}}.
In particular, this is plausibly a model of the boundary domain walls described in
\cite[section 4]{Bachas:2001vj}, which for AdS$_3$/CFT$_2$ separate boundary CFTs / universes of different central charge.  
Candidates for the interfaces in question are described in
\cite{Harris:2025wak,Harris:2025klp}.

So far we have discussed the bulk description of the topological point operators of the
decomposing boundary, using the methods of \cite{Apruzzi:2022rei}. 
This is also consistent with ideas of \cite{Heckman:2024oot}, and we briefly outline the dictionary here.
Following \cite[section 3]{Heckman:2024oot}, extended to a one-form symmetry,
suppose we have a global symmetry on the boundary, described by
some Noether current $j$, so that $d * j = 0$.
Suppose it is dual to a gauge symmetry in the bulk, with tensor field potential $A$ whose restriction to the boundary is a boundary tensor field potential $a$.  Here, the bulk gauge field is $A = B_2$, 
and the boundary Noether current is $*j = * h_3$ (restricted to the boundary).  The $F^{\rm dual}$ of their notation is $* h_3$ here, and then their bulk operator
\cite[equ'ns (3.2), (3.3)]{Heckman:2024oot}
\begin{equation}
    \exp\left( 2 \pi i \sigma \int_{Y_{D-1}} F^{\rm dual} \right),
\end{equation}
with $Y_{D-1}$ a point,
appears to coincide with the symmetry operator given earlier.

\subsection{Analogies with two-dimensional pure Yang-Mills}

In this section, we will describe parallels between
the boundary theory decomposition in AdS$_3$/CFT$_2$ and the decomposition of the Gross-Taylor string describing two-dimensional pure Yang-Mills theory as a target space theory.

Recall that in AdS$_3$/CFT$_2$, the sum over connected worldsheets computes $\log {\mathfrak Z}$, where ${\mathfrak Z}$ is the grand canonical partition function, see e.g.~\cite[equ'ns (2.3)-(2.4)]{Eberhardt:2021jvj}, \cite[equ'n (4.6)]{Knighton:2024pqh}.  The universe Sym$^N M$, meaning the CFT with
that target space, contains a sum over all worldsheet covers
of total degree equal to $N$.
The idea is as follows.  Consider a sigma model with target Sym$^N M$.
This is an $S_N$ orbifold of a sigma model on a product of $N$ copies
of $M$, $M \times M \times \cdots \times M$.  The copies are permuted
by $S_N$, so a map $\phi: \Sigma \rightarrow {\rm Sym}^N M$
contributing to the sigma model with target Sym$^N M$ is equivalent to
a map from a covering space $\tilde{\Sigma}_{\phi}$ to one copy of $M$,
$\tilde{\Sigma}_{\phi} \rightarrow M$, where $\tilde{\Sigma}_{\phi}$ is
determined in part by $\phi$.
(See for example \cite{Dijkgraaf:1996xw,Bantay:1997ek,Bantay:1998fy,Bantay:2001ay,Haehl:2014yla,Knighton:2024pqh,Eberhardt:2021jvj}.)

We can, for example,  express this intuition more concretely as
the following identity for
the partition function for the CFT of a sigma model with target Sym$^N M$, on
conformal boundary $\Sigma$ of arbitrary genus
\cite[equ'n (7)]{Bantay:1998fy}, 
\cite[appendix B.1, equ'n (B.3)]{Haehl:2014yla},
\cite[equ'ns (4.3)-(4.4)]{Knighton:2024pqh}, 
\cite[equ'ns (2.2)-(2.4), appendix C.2]{Eberhardt:2021jvj}:
\begin{equation}
Z(\Sigma, {\rm Sym}^N M) \: = \:
\frac{1}{N!} \sum_{\phi: \pi_1(\Sigma) \rightarrow S_N} Z(\tilde{\Sigma}_{\phi},
M)
\: = \: 
\sum_{ \tilde{\Sigma} \rightarrow \Sigma, {\rm deg}=N}
\frac{ Z(\tilde{\Sigma}, M) }{
| {\rm Aut}( \tilde{\Sigma}/\Sigma) | }.
\end{equation}

The structure above, the restriction to covers of fixed degree, has a close analogue in the behavior of two-dimensional
pure Yang-Mills.  Recall it
was argued many years ago that two-dimensional pure Yang-Mills
has an interpretation as the target-space theory of a string
theory, see for example
\cite{Gross:1992tu,Gross:1993hu,Gross:1993yt,Gross:1993cw,Cordes:1994sd,Cordes:1994fc,Moore:1994dk,Ramgoolam:1994ba,Horava:1993aq,Horava:1995ic}.
More recently, it was also argued \cite{Nguyen:2021naa}
that two-dimensional pure Yang-Mills decomposes into invertible field
theories (quantum field theories with one-dimensional state spaces),
indexed by irreducible representations of the gauge group.

These two perspectives on two-dimensional pure Yang-Mills were reconciled
in \cite{Pantev:2023dim}, which argued that the universes of the
Nguyen-Tanizaki-\"Unsal decomposition \cite{Nguyen:2021naa}
correspond\footnote{
At the time \cite{Pantev:2023dim} was written, there was a technical
question, described there, of how one could realize a total instanton
restriction.  However, that issue was later resolved in 
\cite{Perez-Lona:2025add}.
} to sigma models restricted to maps of a fixed degree, 
meaning fixed worldsheet instanton number.
More precisely, a fixed Nguyen-Tanizaki-Unsal \cite{Nguyen:2021naa} universe, in a chiral sector, corresponds to a nonnegative integer $N$ plus a Young diagram with $N$ boxes.  In that language, the degree of the sigma model map is $N$.  Restricting the sigma model to fixed $N$ corresponds to summing over a subset of the Nguyen-Tanizaki-Unsal universes, namely those for Young diagrams of the
same size $N$.

Restrictions on instantons, such as the restriction above on sigma model maps, are a common feature of decomposing theories, see for example
\cite{Pantev:2005rh,Pantev:2005wj,Pantev:2005zs,Hellerman:2006zs,Hellerman:2010fv,Sharpe:2014tca,Tanizaki:2019rbk}, 
though in typical cases, one merely restricts to, for example, instantons of degree satisfying a divisibility criterion.  `Total' restrictions, to no instantons or to instantons of a fixed
degree, also exist \cite{Perez-Lona:2025add}, though they have been described less frequently. 

In particular, in both the AdS$_3$/CFT$_2$ examples of this paper and also in the Gross-Taylor description of two-dimensional pure Yang-Mills, one sees a decomposition into universes of fixed degree.

While this paper was being completed, the paper \cite{Gaberdiel:2026ayj} appeared, describing two-dimensional pure Yang-Mills in the language of tensionless strings.  We have not had the chance to read it carefully, but it appears to be broadly consistent with this work in the sense that sums of Nguyen-Tanizaki-Unsal \cite{Nguyen:2021naa} universes of the decomposition of two-dimensional pure Yang-Mills, corresponding to Young diagrams of fixed size $N$, coincide with
symmetric products in \cite{Gaberdiel:2026ayj}, which also appear in this paper as the universes of a decomposition.  We leave a more detailed comparison for future work.

\subsection{Beyond tensionless strings}  \label{sect:ads3:beyond}

Tensionless strings amount to a special case of the AdS$_3$/CFT$_2$ correspondence, so it is natural to ask to what extent the same ideas can apply more generally.

First, consider the case that $Q_5 = k > 1$ is fixed, but $Q_1$ varies.  
In this case, it has been conjectured 
\cite[section 2.4, 3.5]{Aharony:2024fid} that, for Dirichlet boundary conditions, the boundary theory is described by a grand canonical ensemble of the form \cite[equ'n (3.24)]{Aharony:2024fid}
\begin{equation} \label{eq:fixedk-gt-one}
    \sum_{Q_1} p^{Q_1 Q_5} Z_{Q_1, Q_5}, 
\end{equation}
and if $Q_1$ is coprime to $Q_5$, then $Z_{Q_1, Q_5}$ is the partition function of a CFT on the same moduli space as Sym$^{Q_1 Q_5} T^4$, for compactifications on $S^3 \times T^4$.  (The same reference suggests one might need to restrict the sum to values of $Q_1$ which are coprime to $Q_5$.) 

Next, consider the case $Q_1 = N$ is fixed, and 5-brane charge $Q_5$ varies.
We have not found any literature discussing this case.  Nevertheless, U-duality suggests such configurations may exist.  Consider a type IIB compactification on $S^3 \times T^4$ to AdS$_3$.
In this case, suppose one S-dualizes then T-dualizes on all four circles then applies S-duality again.
Broadly speaking, this should map  F1 $\rightarrow$ D1 $\rightarrow$ D5 $\rightarrow$ NS5.
The tensionless string at $(Q_1,Q_5) = (N,1)$ maps to $(Q_1,Q_5) = (1,N)$, one unit of F1 charge in the level-$N$ background, which is strongly coupled, as \cite[equ'n (2.3)]{Aharony:2024fid} gives
\begin{equation}
    g_6^2 \: = \: Q_5/Q_1, \: \: \:
    g_{10}^2 \: \propto \: Q_5/Q_1.
\end{equation}  
Naively, for Dirichlet boundary conditions on the two-form obtained by reducing $B_6$ on $T^4$ in the dual frame, one would expect a grand canonical ensemble of the form
\begin{equation} \label{eq:udual-ensemble}
    \sum_{Q_5} \tilde{p}^{Q_1 Q_5} Z_{Q_1, Q_5}, 
\end{equation}
where $\tilde{p}$ is related to the dual-frame string coupling.

In the proposal above, $B_6$ wrapped on $T^4$ would give a second two-form tensor potential in AdS$_3$.  The presence of two two-form potentials in AdS$_3$ is formally a reason one might expect two different grand canonical ensembles (one in $Q_1$, one in $Q_5$), and also formally suggests that there might also be a third grand canonical ensemble, in the form of a double sum, over both $Q_1$ and $Q_5$.

\section{Examples in other dimensions}  \label{sect:otherdims}

So far in this paper we have primarily focused on AdS$_3$/CFT$_2$ duals describing decomposition
in the boundary CFT.  However, the analysis of section~\ref{sect:genl} applies to more general AdS$_{d+1}$/CFT$_d$ theories with Dirichlet boundary conditions on
a $d$-form tensor field potential $C_d$.  In all such cases, the boundary CFT will have a global $(d-1)$-form symmetry, and decompose.  In particular, decomposition makes predictions for more general dimensions, for example predicting that partition functions on connected boundaries have the form of grand canonical ensembles, and predicting factorization of boundary partition functions in cases with multiple boundary components.  

In this section we will briefly review the literature on other pertinent examples of AdS/CFT correspondence, and compare to the predictions of decomposition.  The highlights are summarized
in table~\ref{table:otherdims}.

\begin{table}[ht]
\begin{center}
\begin{tabular}{ccccc}
Bulk & Potential, Flux & Flux counts & Domain wall & Dirichlet b.c.~ensemble
\\ \hline
AdS$_2$ & $A, F = dA$ & charge $q$ & charged particle
& $\sum_{\vec{q}} \exp(-2 \pi \vec{e} \cdot \vec{q}) d_{\rm micro}(\vec{q})$
\\
AdS$_3$ & $B, H = dB$ & F1 number $N$ & string & 
$\sum_N p^N Z_{ {\rm Sym}^N }$
\\
AdS$_4$ & $C_3, F_4$ & M2 number $N$ & M2-brane &
$\sum_N \exp(\mu N) Z_{\rm ABJM}(N)$
\\
AdS$_5$ & $C_4, F_5$ & D3 number $N$ & D3-brane &
sum over rank $N$
\\
AdS$_7$ & $C_6, F_7$ & M5 number $N$ & M5-brane & sum over (2,0) theories
\end{tabular}
\caption{\label{table:otherdims} A brief summary of examples and candidate examples of AdS/CFT exhibiting decomposition.
}
\end{center}
\end{table}

\begin{itemize}
\item {\bf AdS$_2$}.  
Boundary conditions are discussed in \cite{Sen:2008yk}, 
\cite[section 1]{Sen:2008vm}.
\begin{itemize}
\item One boundary condition is to fix the electric field at the boundary,
which ends up implying that the boundary CFT has states of fixed charge.
To accomplish this, one adds a topological term, realized as a Wilson line
\begin{equation}
\exp\left( -i q \oint A \right).
\end{equation}

\item The other boundary condition is to fix the constant modes of the
gauge field at the boundary, which gives a sum over charges,
explicitly \cite[equ'n (1.4)]{Sen:2008vm}
\begin{equation} \label{eq:ads2:sen}
Z_{ {\rm AdS}_2 }^{\rm finite}(\vec{e}) \: = \: \sum_{\vec{q}} d_{\rm micro}(\vec{q})
\exp(- 2 \pi \vec{e} \cdot \vec{q})
\end{equation}
(in the notation of the reference).  The same reference cautions that~(\ref{eq:ads2:sen}) ``may exist only in special circumstances'' \cite[section 3, above (3.16)]{Sen:2008vm}, as it involves integrating over a nonnormalizable mode.  We also note that in $d=1$, a $(d-1)$-form symmetry is an ordinary symmetry, so that decomposition reduces to the familiar splitting of the Hilbert space into charge sectors with
\begin{equation}
    {\rm Tr}\, \exp\left( - \beta H + \mu Q \right) \: = \: \sum_q \exp(\mu q) Z_q.
\end{equation}
\end{itemize}

\item {\bf AdS$_4$}.
Consider M theory on AdS$_4 \times S^7$, where $F_4$ is taken
to be proportional to the volume form on the AdS factor, and the dynamical
domain walls in AdS$_4$ are M2-branes, coupling to $C_3$.  

A pair of analogous ensembles relating M2-branes in 
AdS$_4 \times S^7/{\mathbb Z}_k$  to ABJM on the boundary with
gauge group $U(N)_k \times U(N)_{-k}$ and Chern-Simons level $k$
is described in \cite[section 2]{Gautason:2025plx}, \cite{Bobev:2026gir}.
Our reading is that fixing a boundary value of $C_3$ gives a grand
canonical ensemble with chemical potential $\mu$, while the conjugate
choice fixes the rank $N$, which is the flux of $* F_4$ through the internal space, so that
$N$ is the number of M2-branes.  The grand canonical partition function listed in the table above is the Fermi gas partition function from \cite[equ'n (3.9)]{Marino:2011eh}, for ABJM theory.

The chemical potential $\mu$ is discussed in \cite{Bobev:2026gir}.
From \cite[equ'ns (2.17), (4.11)]{Bobev:2026gir},
\begin{equation}
\mu \: = \: {\cal F} \frac{L^3}{\ell_p^3},
\end{equation}
where $L$ is the AdS$_4$ length scale, and ${\cal F}$ depends upon the boundary manifold, but not
$L/\ell_p$.
Some examples of boundary manifolds and ${\cal F}$ are listed in
\cite[equ'n (4.15)]{Bobev:2026gir},
summarized below:
\begin{center}
\begin{tabular}{cc}
Boundary & ${\cal F}$ \\ \hline
Round $S^3$ & $1$ \\
Squashed $S^3_b$ & $(1/4)(b + b^{-1})^2$ \\
$S^1 \times_{\omega} S^2$ (Kerr-Newman) & $(\omega+1)^2/(2 \omega)$ \\
$S^1 \times \Sigma_g$ & $1-g$
\end{tabular}
\end{center}
where $\Sigma_g$ is a Riemann surface of genus $g$.
In the last case, for $S^1 \times \Sigma_g$,
\begin{equation}
\exp(\mu N) \: = \: \left( \exp(L^3 / \ell_p^3 ) \right)^{N(1-g)}
\: = \: \left( \exp(L^3 / 2 \ell_p^3 ) \right)^{N \chi(\Sigma_g)},
\end{equation}
and so the fugacity can be interpreted as an Euler-number counterterm,
albeit just for the $\Sigma_g$ factor.  That said, we emphasize that to be able to interpret the fugacity in terms of tensoring a theory with an invertible field theory, the fugacity does not necessarily need to be of this form.

For Dirichlet boundary conditions, decomposition predicts a disjoint union, which in the present case 
would naturally be of the form
\begin{equation}
\bigsqcup_N p^N {\rm ABJM}_N.
\end{equation}
See also e.g.~\cite{Bergman:2020ifi,vanMuiden:2026nsp}.

\item {\bf AdS$_5$}.
Consider IIB on AdS$_5 \times S^5$.  Here, $F_5$ is self-dual, so the fluxes
through $S^5$ and AdS$_5$ are Hodge duals.  

Analogous pairs of ensembles in AdS$_5 \times S^5$ are discussed
in \cite{vanMuiden:2026lno}.  One ensemble involves a boundary theory
at fixed rank.  The other involves a fixed potential on the boundary,
yielding a grand canonical ensemble of theories at fixed chemical potential.

The dynamical domain walls
are D3-branes.  
The disjoint union predicted by decomposition for Dirichlet boundary conditions in this case would
be expected to be of the form
\begin{equation}
\bigsqcup_N p^N {\cal T}_N,
\end{equation}
where ${\cal T}_N$ is four-dimensional ${\cal N}=4$ supersymmetric
$U(N)$ gauge theory.

One might ask\footnote{We would like to thank R.~Gopakumar for asking this question.
}
about the interpretation of rank-changing transitions in this context.  One way to change the rank is to split off a brane from the stack \cite[section 3]{Seiberg:1999xz}, so that it moves in the bulk, separating regions of flux $N$ and $N-1$ \cite[section 4.3]{Witten:1998xy}.  In a $U(N)$ gauge theory, this corresponds to changing an adjoint scalar vev to Higgs $U(N)$ to $U(N-1) \times U(1)$. For finite vevs, we claim this does not change the universe.  The universe is fixed by the flux at the conformal boundary, which in this case is fixed to be $N$, at least for any finite vev.  Coulomb vacua are distinguished by ordinary local operators such as $\langle {\rm tr} \phi^k \rangle$ (for $\phi$ an adjoint-valued scalar), whereas universes are distinguished by topological point operators, which are distinct.  
On ${\mathbb R}^4$ the vev is a modulus, and the brane sits at any finite radius.  On a boundary of positive scalar curvature, such as $S^3 \times {\mathbb R}$, the energy of the brane diverges as it approaches the boundary \cite[section 3.1]{Seiberg:1999xz}.  In either case the flux at the conformal boundary is unchanged, so we do not expect universe-changing transitions.

Recently, a bulk derivation \cite{Dowd:2026pkl} of the giant
graviton expansion (GGE) of \cite{Murthy:2022ien} was proposed for the $\tfrac12$-BPS index $Z_N(q)$
of $U(N)$ ${\cal N}=4$ super Yang--Mills.
In that expansion,
$Z_N/Z_\infty = \sum_{m\ge 0} G_N^{(m)}$, where $G_N^{(m)}$ is an integral over
the supergroup $U(m|m)$ whose only dependence on $N$ is through an insertion
$(\mathrm{Ber}\,\breve U)^N$ of the Berezinian. The authors identify this
matrix model with the fluctuations of $m$ pairs of mutually BPS D5-branes, each
wrapping an $S^4\subset S^5$ and extended along an AdS$_2\subset $AdS$_5$, ending
on conjugate antisymmetric Wilson lines at the boundary. 
They argue that the Berezinian does not arise from a one-dimensional Chern-Simons term at the boundary. Instead, one must go beyond the near-horizon geometry of the D3-branes and work in a grand canonical ensemble with a fugacity $p$ for $N$, in which 
\begin{equation}
\sum_{N=0}^\infty p^N (\mathrm{Ber}\,\breve U)^N
 \: = \: \frac{1}{1 - p\,\mathrm{Ber}\,\breve U}
 \: = \: \exp\left(\sum_{n\ge1}\frac{p^n}{n}\,\mathrm{Ber}\,(\breve U^n)\right).
\end{equation}
The Berezinian is then a determinant insertion due to adding a D3-brane to the ensemble, which can be written as the contribution of a bosonic mode $B^\dagger$ of unit D3-brane charge, mapping ${\cal H}_N\to{\cal H}_{N+1}$.

This is consistent with the previous paragraph. There, the D3-brane is a finite-energy excitation of a fixed universe and cannot reach the boundary. 
Here, the branes that reach the boundary are D5-branes, which carry no D3-brane charge, and $N$ is changed not by a process in AdS$_3$ but by adding a D3-brane.
$B^\dagger$ does not commute with $\hat{N}$, while the Hamiltonian does, so $B^{\dagger}$ relates different universes without inducing transitions between them.

This structure can be interpreted in terms of decomposition. The grand
canonical ensemble is the theory $\bigsqcup_N p^N {\cal T}_N$ obtained from Dirichlet
boundary conditions on $C_4$, the operator $\hat N$ measuring D3-brane charge
generates the topological point operator $U_{\sigma} = p^{ \hat{N}}$ of the three-form symmetry, and $p$ weights
the universes. The probe branes detect the universe only through the
one-dimensional representation $\mathrm{Ber}^N$ of $U(m|m)$: projecting onto
universe $N$ inserts $(\mathrm{Ber}\,\breve U)^N$, while summing over universes
inserts the kernel above, which is the Fock-space trace of
$(p\,\mathrm{Ber}\,\breve U)^{\hat N}$ with $\hat N = B^\dagger B$. Since
$B^\dagger$ maps between universes, it is not a local operator of the boundary
theory; we identify it with a domain wall, a D3-brane, separating universes $N$
and $N+1$. The GGE index $m$, by contrast, is not a universe label. Rather, a
contribution to $Z_N$ of the form $x^N$ is a simple pole at $p=1/x$ of
${\mathfrak Z}(p,q)=\sum_N p^N Z_N(q)$, so universes are the Taylor coefficients of
${\mathfrak Z}$ about $p=0$, and giant gravitons are its poles. For the $\tfrac12$-BPS
index, ${\mathfrak Z}=1/(p;q)_\infty$ and
\begin{equation}
\frac{{\mathfrak Z}(p,q)}{Z_\infty(q)} \: = \: \sum_{j\ge 0}\frac{c_j(q)}{1-p\,q^j},
\qquad
c_j(q) \: = \: \frac{(-1)^j q^{j(j+1)/2}}{(q;q)_j},
\end{equation}
where the pole at $p=1$ describes the graviton gas, and the remaining poles
arise where $p\,\mathrm{Ber}\,\breve U=1$ on the residue locus of the $U(m|m)$
integrals. 
This is the analogue of the poles of the grand canonical partition function of the tensionless string, which \cite[sections 6.1-6.2]{Eberhardt:2021jvj} associated with classical bulk geometries.

\item {\bf AdS$_7$}.
Consider M theory on AdS$_7 \times S^4$, following \cite[section 3]{Gautason:2025plx}, with Dirichlet boundary conditions on the six-form tensor potential.  Here $F_7 = * F_4$ is proportional
to the volume of AdS$_7$, and the walls are M5-branes (dual to M2-branes).
On the symmetry grounds we have discussed, it is natural to predict that the boundary theory
for Dirichlet boundary conditions is of the form
\begin{equation}
\bigsqcup_N p^N {\cal T}_{(2,0)}(A_{N-1}).
\end{equation}

\end{itemize}

In all of the examples above, the fugacity can be absorbed into a modification of the
universe by tensoring with an invertible field theory.  In some cases, this can be accomplished
by interpreting the fugacity as an Euler-number counterterm.  In other cases,
we can also add topological terms to the action.
For example, in all of the examples above, we can add a term 
\begin{equation}
2 \pi i N \int_{\partial} C_d
\end{equation}
to the action of boundary theory ${\cal T}_N$, which (since Dirichlet boundary
conditions fix the value of $C_d$) multiplies the partition function by
a factor of
\begin{equation}
\exp\left( 2 \pi i N \int_{\partial} C_d \right),
\end{equation}
or equivalently $p^N$ for
\begin{equation}
p \: = \: \exp\left( 2 \pi i \int_{\partial} C_d \right).
\end{equation}

Let us also consider boundary factorization in these examples.
If the boundary theory is a local QFT, as occurs in the case of tensionless strings and was discussed in section~\ref{sect:decomp-vs-ensemble},
and if the boundary $\Sigma$ has multiple disconnected components,
\begin{equation}
    \Sigma \: = \: \Sigma_1 \sqcup \Sigma_2 \sqcup \cdots \sqcup \Sigma_n,
\end{equation}
then locality implies the grand canonical partition function should
factorize
\begin{equation}
    {\mathfrak Z}(\Sigma) \: = \: {\mathfrak Z}(\Sigma_1) \, {\mathfrak Z}(\Sigma_2) \cdots {\mathfrak Z}(\Sigma_n),
\end{equation}
where each ${\mathfrak Z}(\Sigma_i)$ is of the form of a grand canonical ensemble, with its own fugacity, as consistent with decomposition.
This would distinguish decomposition from ensembles in the sense of JT gravity, which behaves differently.  It would also mean that connected saddles of the Maldacena-Maoz type \cite{Maldacena:2004rf} either do not contribute with Dirichlet boundary conditions, or are cancelled, in AdS$_{4,5,7}$ as in AdS$_3$. 

Alternatively, if the boundary theory is not described by a local QFT (because of fields traversing wormholes), boundary partition functions for boundaries with multiple connected components could take a more complicated form,
mixing decomposition and ensembles.
We leave this for future work.

There are also analogous conjectures in discrete cases.
Consider for example AdS$_4 \times S^7/{\mathbb Z}_k$.
The holographic dual is ABJ theory \cite{Aharony:2008ug,Aharony:2008gk}, a $U(N + \ell)_k \times U(N)_{-k}$
gauge theory, where $\ell$ corresponds to the choice of discrete torsion, arising 
from $H^4(S^7/{\mathbb Z}_k, {\mathbb Z}) \cong {\mathbb Z}_k$.
The paper \cite{Yu:2024jtk} discusses the closely related idea of
summing over values of $\ell$.
In that reference, a single ABJ theory has a ${\mathbb Z}_k$ $(-1)$-form
symmetry generated by M5-branes on a submanifold $S^3/{\mathbb Z}_k \subset
S^7/{\mathbb Z}_k$.

The same paper also describes a string-theory realization of Tanizaki-\"Unsal
instanton restrictions \cite{Tanizaki:2019rbk} 
in four-dimensional ${\cal N}=4$ supersymmetric
Yang-Mills theory.

In passing, we note that the paper \cite{Najjar:2025htp} looked at 
modified instanton sums in Klebanov-Strassler \cite{Klebanov:2000hb}.
However, in this case, there are no BPS 3-dimensional defects that
can serve as the walls of a discrete 3-form symmetry, so a genuine
${\mathbb Z}_p$ 3-form symmetry does not appear to be consistent,
though \cite[section 3.3, under equ'n (3.79)]{Najjar:2025htp} did obtain a ${\mathbb Z}_p$ symmetry as a subgroup of a continuous one, and concluded that a 4-group structure can be defined.

\section{Alternative:  direct-sum boundary conditions}  \label{sect:alt}

An alternative approach to AdS/CFT duals of decomposition is to consider AdS/CFT theories with a direct sum of boundary conditions
(called ``non-simple'' in the context of SymTFT constructions in e.g.~\cite[section 5.3]{Lin:2025oml}, \cite[section 3]{Robbins:2025urk}, where one has one physical boundary but the symmetry boundary is a direct sum).  The idea here is that the summands must share the same bulk theory,
and differ solely in boundary data.  In particular, if the summands differ only in the topological sector (for example, Lagrangian subgroups for $BF$
fields), then the bulk metric and local fields have identical asymptotics. 
(In other words, the setup is akin to an open string theory, where one can change the Chan-Paton factors for a fixed bulk worldsheet theory.)

In this section we will very briefly outline AdS duals to a boundary theory containing a disjoint union over discrete theta angles \cite{Gaiotto:2010be,Aharony:2013hda}, following \cite{Bergman:2022otk}.  This will give a finite union of boundary theories selected by a non-simple boundary condition, which is a distinct approach from the infinite-union of theories utilizing a bulk tensor field described earlier in this paper.

Let us consider a disjoint union of 4d ${\cal N}=4$ $SU(N)/{\mathbb Z}_N$ gauge theories with different discrete theta angles.  AdS$_5 \times S^5$ duals to these were discussed\footnote{
The paper \cite{Bergman:2022otk} also considered other gauge groups, but for brevity we will only outline $SU(N)/{\mathbb Z}_N$ here.
} in 
\cite[section 2.3]{Bergman:2022otk}.
The different theories are constructed via different boundary conditions
on the NS-NS 2-form $B_2$ and the RR 2-form $C_2$.
These are related by a five-dimensional Chern-Simons term, of
the form \cite[equ'n (2.24)]{Bergman:2022otk}, \cite{Witten:1998wy}
\begin{equation}
\int_{{\rm AdS}_5 \times S^5} B_2 \wedge d C_2 \wedge d C_4
\: = \:
\frac{N}{2\pi} \int_{{\rm AdS}_5} B_2 \wedge d C_2
\end{equation}
forming a BF-type system.  This action implies that $B_2$ and
$C_2$ are quantum-mechanically conjugate.  
As described in \cite[section 2.3]{Bergman:2022otk},
consistent boundary conditions correspond to a maximal set of commuting
observables, and describe the $SU(N)$ and $SU(N)/{\mathbb Z}_N$ theories with
different discrete theta angles.

Consider a non-simple boundary condition, describing for example
a disjoint union of $SU(N)/{\mathbb Z}_N$ theories where every copy has a different 
discrete theta angle.  (On the face of it, this will restrict the allowed $SU(N)/{\mathbb Z}_N$ bundles.)
The holographic dual of an interface between the theories, generating
a shift of the $\theta$ angle, seems to be, following \cite[section 2.1, 2.6]{Bergman:2022otk} a D7-brane, which sources
the type IIB axion $C_0$ related to $\theta$.
The D7-branes wrap the $S^5$, and so are 3-dimensional objects in AdS$_5$, meaning codimension 2 in the bulk, but codimension 1 on the boundary, in the right ballpark to be domain walls.

Now, gauge instantons of integer instanton number are realized by D(-1)-branes in the bulk, see e.g.~\cite{Bianchi:1998nk,Dorey:1999pd,Dorey:2002ik},
and so they should not be affected by manipulations of this form.
However, any instanton restriction arising from manipulations of this form would only constrain the fractional instantons of an $SU(N)/{\mathbb Z}_N$ bundle, and those are realized by boundary effects only.
So, via this boundary-only mechanism, there won't be any restriction
on integer instanton numbers, hence no Tanizaki-\"Unsal 
\cite{Tanizaki:2019rbk} mechanism
specifically, but we can restrict fractional instantons,
as that only relies on boundary data.

In this fashion one can construct other examples of AdS/CFT realizing decomposition on the boundary.  We will leave a more detailed examination for future work.

\section{Conclusions}  \label{sect:concl}

In this paper we have discussed examples of the AdS/CFT correspondence realizing decomposition in the boundary theory.  The bulk of the paper has focused on tensionless strings, in the AdS$_3$/CFT$_2$ correspondence, where we have interpreted a number of results in the literature, such as grand canonical ensembles, multiple dimension-zero operators, and boundary factorization, through the lens of decomposition.  We have also discussed predictions of decomposition for analogous AdS/CFT duals in other dimensions, and we have also briefly discussed alternative constructions giving decomposition on AdS boundaries.

There are several future directions suggested by this work.
For one example, within AdS$_3$/CFT$_2$ and tensionless strings, we have discussed the bulk dual of boundary TPOs, but we have only briefly outlined the nondynamical boundary domain walls and how they extend into the bulk.  We leave that for future work.

Another set of questions involves the status of other AdS$_3$/CFT$_2$ examples beyond the tensionless string.  For example, the U-dual construction of tensionless strings, describing multiple NS 5-branes in a background defined by a fixed number of fundamental strings, seems to have been much less explored.  However, the symmetry arguments presented here suggest that there should be a grand-canonical-type partition function for the boundary theories for Dirichlet boundary conditions.  In fact, as described in section~\ref{sect:ads3:beyond}, formal arguments suggest that there may exist a grand canonical partition function expression in which both the number of fundamental strings and the number of NS 5-branes are allowed to vary.

Similarly, we have outlined analogous predictions and corresponding results for higher-dimensional examples of AdS/CFT in section~\ref{sect:otherdims}, but we leave detailed examinations of those proposals for the future.

Another direction to pursue further is the alternative realizations of decomposition involving non-simple boundary conditions, outlined in section~\ref{sect:alt}.  We leave a more detailed exploration of such constructions for future work.

\section{Acknowledgements}

We would like to thank P.~Banerjee, V.Chakrabhavi, R.~Donagi, L.~Eberhardt, R.~Gopakumar, J.~Heckman, S.~Meynet, V.~Nevoa, A.~Perez-Lona, S.~Raman, D.~Robbins, S.~Roy, and X.~Yu for useful discussions. E.S.~was partially supported by NSF grant
PHY-2609668.

{\bf Statement on AI use:}
The analysis in this paper used assistance from Anthropic Claude.
However, the manuscript was written by the author, who takes full responsibility for any errors.

\appendix

\section{Indexing by nonnegative integers}  \label{app:index}

In this appendix we discuss a rather technical point.
Frequently in decomposition, a theory with a global
$G$ $(d-1)$-form symmetry (for $G$ abelian) decomposes into universes
indexed by irreducible representations of $G$. In most of the examples discussed in this paper,
we have a $U(1)$ $(d-1)$-form symmetry, so one would expect universes indexed by Rep$(U(1)) \cong {\mathbb Z}$, but the universes are indexed
by nonnegative integers, instead of all integers.  The purpose of this
appendix is to understand this apparent discrepancy.

In principle, the universes correspond to minimal idempotents of the
algebra ${\cal A}$ of topological local operators.  A $G$ $(d-1)$-form symmetry
supplies operators $U_g$ ($g \in G$) in the algebra ${\cal A}$, 
so each universe carries a charge
in Rep$(G)$, hence there is a map from universes to Rep$(G)$.

For finite $G$, 
every representation will arise as indexing a universe if and only if
the $U_g$ are linearly independent, so that a full corresponding set of projectors (which are linear combinations) exists, which is typically the case.
For non-finite $G$, linear independence is more complicated.
To make the discussion more clear, consider the case of a $U(1)$ $(d-1)$-form symmetry, denote the TPOs by $U_{\alpha}$ and the projectors by $P_n$ for $n \in {\rm Rep}(U(1)) \cong {\mathbb Z}$.
Formally, these are related by \cite[theorem 8, section 4.3]{serre}, \cite[theorem 4.45]{folland}
\begin{equation}
    U_{\alpha} \: = \: \sum_n \exp(i n \alpha) P_n, \: \: \:
    P_n \: = \: \int \frac{ d \alpha}{2\pi} \exp(-i n \alpha) U_{\alpha}.
\end{equation}
Depending upon the $U_{\alpha}$, there may be values of $n$ for which  
\begin{equation}  \label{eq:missing}
    \int \frac{ d \alpha}{2\pi} \exp(-i n \alpha) U_{\alpha} \: = \: 0
\end{equation}
in which case there is no corresponding projector and, in the QFT setting, no corresponding universe.

We claim that for compact abelian $G$, every character occurs if and only if the map $L^1(G) \rightarrow {\cal A}$, where ${\cal A}$ is the algebra of TPOs, defined by
    \begin{equation}  \label{eq:app:charmap}
        f \: \mapsto \: \int \, f(g) \, U_g \, dg,
    \end{equation}
    is injective.  If a character $\chi_0$ is absent, then $f = \chi_0^*$ is in the kernel.  This is a formal re-statement of~(\ref{eq:missing}).
    For continuous $G$ of dimension $> 0$, linear independence of every finite set of distinct $U_{\sigma}$ does not imply that every character occurs.

To make this discussion concrete, we consider two prototypical examples.
\begin{itemize}
    \item Rotations of the plane.  Take
    \begin{equation}
        U_{\alpha} \: = \: \left[ \begin{array}{rr} \cos \alpha & - \sin \alpha \\
        \sin \alpha & \cos \alpha \end{array} \right] \: = \: (\cos \alpha) I + (\sin \alpha) J,
    \end{equation}
    where $I$ is the $2 \times 2$ identity and
    \begin{equation}
        J \: = \: \left[ \begin{array}{rr} 0 & -1 \\ 1 & 0 \end{array} \right].
    \end{equation}
    Its eigenvalues are $\exp(\pm i \alpha)$, so only $n = \pm 1$ occur, with
    \begin{equation}
        P_{\pm 1} \: = \: \frac{1}{2} \left( I \mp i J \right).
    \end{equation}
    Every other $P_n$ vanishes.  For example,
    \begin{equation}
        P_0 \: = \: \int \frac{d\alpha}{2\pi} U_{\alpha} \: = \: 0.
    \end{equation}
    In terms of the general statement, the $U_{\alpha}$ span only $\{I, J\}$, 
    so any three of them are linearly dependent.  Correspondingly, only
    the characters $n=\pm 1$ occur.
    \item Number operator.  Take $U_{\alpha} = \exp(i \alpha \hat{N})$ acting on some Fock space, where
    $\hat{N} | m \rangle \: = \: m |m\rangle$ for $m = 0, 1,2, \cdots.$
    Then, 
    \begin{equation}
        \exp(i \alpha \hat{N}) | m \rangle \: = \: \exp(i \alpha m) | m \rangle,
    \end{equation}
    so we can write
    \begin{equation}
        \exp(i \alpha \hat{N}) \: = \: \sum_{m \geq 0} \exp(i \alpha m) | m \rangle \langle m |,
    \end{equation}
    and one quickly finds
    \begin{eqnarray}
        P_n & = & \int \frac{d \alpha}{2\pi} \exp(-i n \alpha) \exp(i \alpha \hat{N}),
        \\
        & = & \sum_{m \geq 0} \delta_{m,n} | m \rangle \langle m |,
        \\
        & = & \left\{ \begin{array}{cl}
        | n \rangle \langle n | & n \geq 0,\\
        0 & n < 0.
        \end{array} \right.
    \end{eqnarray}
    In terms of the general statement, characters with $n < 0$ are in the kernel of the
    map~(\ref{eq:app:charmap}).
\end{itemize}

Returning to the present case,
write $P_N$ for the projector onto universe $N$, so that
\begin{equation}
U_{\sigma} \: = \: \exp(2 \pi i \sigma \hat{N}) \: = \:
\sum_{N \geq 0} p^N P_N,
\end{equation}
for $p = \exp(2 \pi i \sigma)$.
Now, consider linear independence.  Take finitely many distinct points $p_i$
on the unit circle, and consider the linear combination
\begin{equation} \label{eq:app:lc1}
\sum_{i=1}^n c_i U_{\sigma_i} \: = \: \sum_{N \geq 0} \left( \sum_i 
c_i p_i^N \right) P_N.
\end{equation}
This vanishes if and only if
\begin{equation}
\sum_i c_i p_i^N \: = \: 0
\end{equation}
for every $N \geq 0$.  Using just $N = 0, 1, \cdots, n-1$ gives an
$n \times n$ Vandermonde system with determinant 
\begin{equation} \label{eq:app:lc3}
\prod_{i < j} (p_i - p_j) \: \neq \: 0,
\end{equation}
so all the $c_i = 0$.  This only requires $n$ consecutive values of $N$,
so nonnegative integers suffice for linear independence.
In terms of the general statement at the start of this appendix, 
equations~(\ref{eq:app:lc1})-(\ref{eq:app:lc3}) 
show that every finite set of distinct $U_{\sigma}$ is linearly independent, although only $N \geq 0$ occur.

In the examples of this paper, nonnegativity of $N$ is automatic.  
As a practical matter, the characters $p \mapsto p^N$ for $N \geq 0$
are the ones that are analytic near $p=0$, which is important for convergence of ${\mathfrak Z}(p)$.  (See also the note in section~\ref{sect:genl:dirichlet} on constraining $p$ for convergence.)

In the case of, for example, two-dimensional pure Maxwell theory,
which decomposes into universes indexed by all charges $q \in {\mathbb Z}$,
there is a charge conjugation symmetry $q \mapsto -q$ at $\theta = 0$.
By contrast, in the AdS$_3$/CFT$_2$ examples occupying most of this paper,
$N$ is counting objects, and there is no charge conjugation symmetry.

\end{document}